\documentclass[%
reprint,
amsmath,amssymb,
pre,   
]{revtex4-2}

\usepackage{graphicx}
\usepackage{dcolumn}
\usepackage{bm}

\begin{document}
	
	\preprint{APS/123-QED}
	
	\title{Shaping collective intelligence through information sharing between self-learning and social learning}
	
	\author{Xinyu Zhang}
	\email{zhangxinyu2604@stu.xidian.edu.cn}
	\affiliation{%
		School of Mechano-Electronic Engineering, Xidian University, Xi'an, Shaanxi, China
	}%
	
	\author{Te Wu\thanks{Corresponding author}}
	\email{wute@pku.edu.cn}
	\affiliation{%
		School of Mechano-Electronic Engineering, Xidian University, Xi'an, Shaanxi, China
	}%
	
	\author{Feng Fu\thanks{Corresponding author}}
	\email{fufeng@gmail.com}
	\affiliation{%
		Department of Mathematics, Dartmouth College, Hanover, NH 03755, USA;
		Department of Biomedical Data Science, Geisel School of Medicine at Dartmouth, Lebanon, NH 03756, USA
	}%
	
	\date{\today}

	\begin{abstract}		
		Social learning in multi-agent systems can enhance collective intelligence but may also lead to maladaptive cascades. Existing studies of agents' self-learning strategies, including value shaping (VS), decision biasing (DB), and social feature learning (SFL), typically assume well-mixed populations. However, real-world interactions are highly structured, and information often propagates locally. Here, we compare the performance of these self-learning strategies on square lattices under complete and selective sharing of social information by neighboring decision-makers. Our results show that spatial structure alters the well-mixed baseline by introducing propagation delays and preserving behavioral diversity: propagation delays prevent premature consensus, while spatial heterogeneity enables readaptation after environmental changes. The three strategies exhibit distinct behaviors: VS accumulates positive social reinforcement for the outdated option under complete sharing, leading to lock-in, whereas selective sharing largely eliminates this lock-in; DB maintains adaptability without long-term bias; and SFL tracks reversals reliably but with lower peaks and shallower post-reversal recovery than DB. Notably, the conformity exponent $\theta$ has no qualitative effect on any strategy under each sharing regime, as local neighborhoods limit sample sizes, and local consensus leaves little heterogeneity to sample. This observation differs remarkably from that in well-mixed populations. Our work shows how spatial structure and local information sharing jointly affect collective performance, offering insights into collective decision-making in spatially structured populations.
	\end{abstract}
	
	\maketitle
	
	\clearpage

	\section{Introduction}
	
	Social learning is a key process in multi-agent systems and a fundamental mechanism for information aggregation, through which agents adjust their responses by observing the actions and outcomes of others~\cite{1,8,45}. Its collective consequences are double-edged~\cite{2,60}: social information can generate collective intelligence that exceeds individual capacity~\cite{7}, yet it can also systematically drive groups toward erroneous consensus through informational cascades~\cite{2,3}. A central question thus remains: what drives the shift from collective intelligence to collective rigidity---a question at the intersection of statistical physics~\cite{4,5}, network science~\cite{6,7}, and cognitive science~\cite{8,9}. Collective intelligence is often assessed along two dimensions: consensus efficiency and readaptation capacity. The first is defined as how rapidly a group converges on the currently optimal option~\cite{40}; the second as how quickly and completely the group reorients itself after an environmental change~\cite{17}.
	
	Self-learning updates value estimates through direct experience, whereas social learning uses others' actions to guide behavior. Recent computational models have introduced several strategies for integrating social information, with theoretical roots in cultural evolution theory and social neuroscience~\cite{10,11,12}. Among these are value shaping (VS) and decision biasing (DB)~\cite{13}, together with the more recently proposed social feature learning (SFL)~\cite{14}. Social updating is absent in three cases: when observational rate $\alpha_{\text{obs}}=0$, when there are no decision-maker neighbors, or when no positively rewarded action is disclosed under selective sharing. For a decision-maker this reduces the update to self-learning, whereas an observer in that round does not update its valuation. Conversely, when self-learning rate $\alpha_{\text{ind}}=0$, VS and DB rely on social pseudo-rewards while SFL updates only its social weight~\cite{13,14}. Relative to self-learning, the three strategies operate at different levels of the learning architecture. VS lets social information enter the value update itself, making social pseudo-rewards indistinguishable from personal experience. DB leaves the core value function untouched and only biases action selection through a working copy. It therefore stays closest to pure self-learning, with social information entering only as an action bias. SFL does not maintain a separate value table; instead, it adjusts feature weights that determine $Q_i$, including the weight of social versus internal features, acting as a meta-learning layer on top of self-learning. Conceptually, the three strategies correspond to a persistent valuation bias, a transient action modulation, and an adaptive weighting, respectively. The choice among these three strategies reflects the three principal channels through which social information can enter a reinforcement-learning architecture: reward level (VS), action level (DB), and representation level (SFL). All three therefore remain comparable under the same decision rule, environment, and sharing regime. For example, VS resembles accepting a friend's restaurant recommendation as a lasting change in preference. DB resembles following colleagues to lunch without revising one's long-term taste. SFL resembles learning how much to trust a review platform based on its past accuracy. In well-mixed populations, Suganuma et al.~\cite{15} showed that VS favors efficiency in stable environments, whereas DB promotes adaptability under volatility. SFL performs intermediately and generally falls below DB in collective tracking performance. There, a larger conformity exponent $\theta$ impairs the ability of VS to track the new optimum after a reversal of the payoff environment, whereas DB remains largely unaffected~\cite{15}. However, whether these patterns observed in well-mixed settings persist under spatial structuring remains an open question.
	
	Some existing studies of social learning rely on well-mixed populations. For instance, human experiments in fully observable interactive settings~\cite{16}, as well as simulation studies, often use well-mixed populations as a baseline~\cite{18} or compare them with networked populations~\cite{6}. Real populations, however, differ greatly from this idealization~\cite{17,19}. From animal groups~\cite{20} to human societies~\cite{22,23}, individuals are embedded in inhomogeneous spatial topologies, where information propagates only through local neighborhoods, introducing spatiotemporal delays and wave-like diffusion~\cite{21,24}. Well-mixing is a mean-field approximation that breaks down under spatial locality, owing to propagation delays~\cite{25} and spatial correlations among decisions~\cite{26}. Earlier work has shown that spatial structure affects decision quality and cooperation rates~\cite{27,28,50,57}, as well as cultural evolution~\cite{29,36}; local networks may induce topological-frustration-driven ordering~\cite{30}, while propagation delays can desynchronize positive feedback across distant regions~\cite{31}, and environmental stochasticity can qualitatively reshape evolutionary outcomes even when the underlying game is unchanged~\cite{62}. The strength of conformity effects also depends on the diversity and variability of available social information~\cite{32,34}.
	
	Together, these results suggest that spatial locality may reshape the adaptability--stability trade-off observed in well-mixed settings~\cite{33}. However, most of these studies, and in particular the well-mixed comparison of VS, DB, and SFL~\cite{15}, considered only a single environmental reversal. Several questions remain open: (i)~how VS, DB, and SFL compare when social information propagates only through local neighborhoods; (ii)~how the information-sharing regime, complete or selective, modulates the trade-off between consensus efficiency and readaptation capacity; (iii)~whether the conformity exponent $\theta$ retains its influence in spatially structured populations~\cite{15,58}; and (iv)~whether the system can sustain adaptation under repeated reversals~\cite{12,34}.
	
	We choose a square lattice with a Moore neighborhood (8 neighbors) to compare VS, DB, and SFL~\cite{37}. Its regular degree eliminates degree heterogeneity as a confounding factor. Being the canonical topology in spatial game theory and opinion dynamics, it also facilitates direct comparison with prior literature. Finally, it provides a conservative baseline, since more heterogeneous topologies may modulate these effects but are unlikely to eliminate them. We consider two sharing regimes: complete sharing, in which all actions are public, and selective sharing, in which only positively rewarded choices are disclosed. We vary the observational learning rate $\alpha_{\text{obs}}$, the self-learning rate $\alpha_{\text{ind}}$, the inverse temperature $\beta$ (which controls action stochasticity), and the conformity exponent $\theta$. We further introduce two spatially specific factors ($\rho$ and cyclic reversals) and one outcome measure (response lag) not jointly examined in earlier well-mixed analyses~\cite{15}: the decision-maker proportion $\rho$, cyclic reversals with varying periods, and the response lag. The local connectivity and periodic boundary conditions of this lattice~\cite{38,39} let us isolate how connectivity shapes collective outcomes~\cite{26}.
	
	Our results show that spatial constraints substantially alter the well-mixed picture: propagation delays prevent premature consensus, while the resulting behavioral diversity enables readaptation after environmental changes. VS exhibits lock-in under complete sharing but remains adaptable under selective sharing in the default regime; DB remains adaptable without long-term bias; SFL tracks reversals reliably but with consistently lower peaks and shallower post-reversal recovery than DB, owing to feature competition. Most notably, $\theta$ has no qualitative effect on VS or DB, in sharp contrast to its pronounced effect for VS in well-mixed populations, because spatial topology and local consensus jointly filter social information; SFL is also insensitive, through the same sampling constraints plus feature competition. These results suggest that topological constraints may take precedence over individual-level bias parameters. The adaptability--lock-in trade-off thus depends not only on the learning strategy, but also on connectivity and information sharing.
	
	Section II introduces the model, update rules, sharing regimes, and spatial topology. Section III presents the main results and identifies the mechanism that neutralizes the conformity exponent. Section IV discusses implications, limitations, and future directions. Appendices A--E provide supplementary results.

	\section{Model}
	\begin{figure*}[t]
		\centering
		\includegraphics[width=0.9\textwidth]{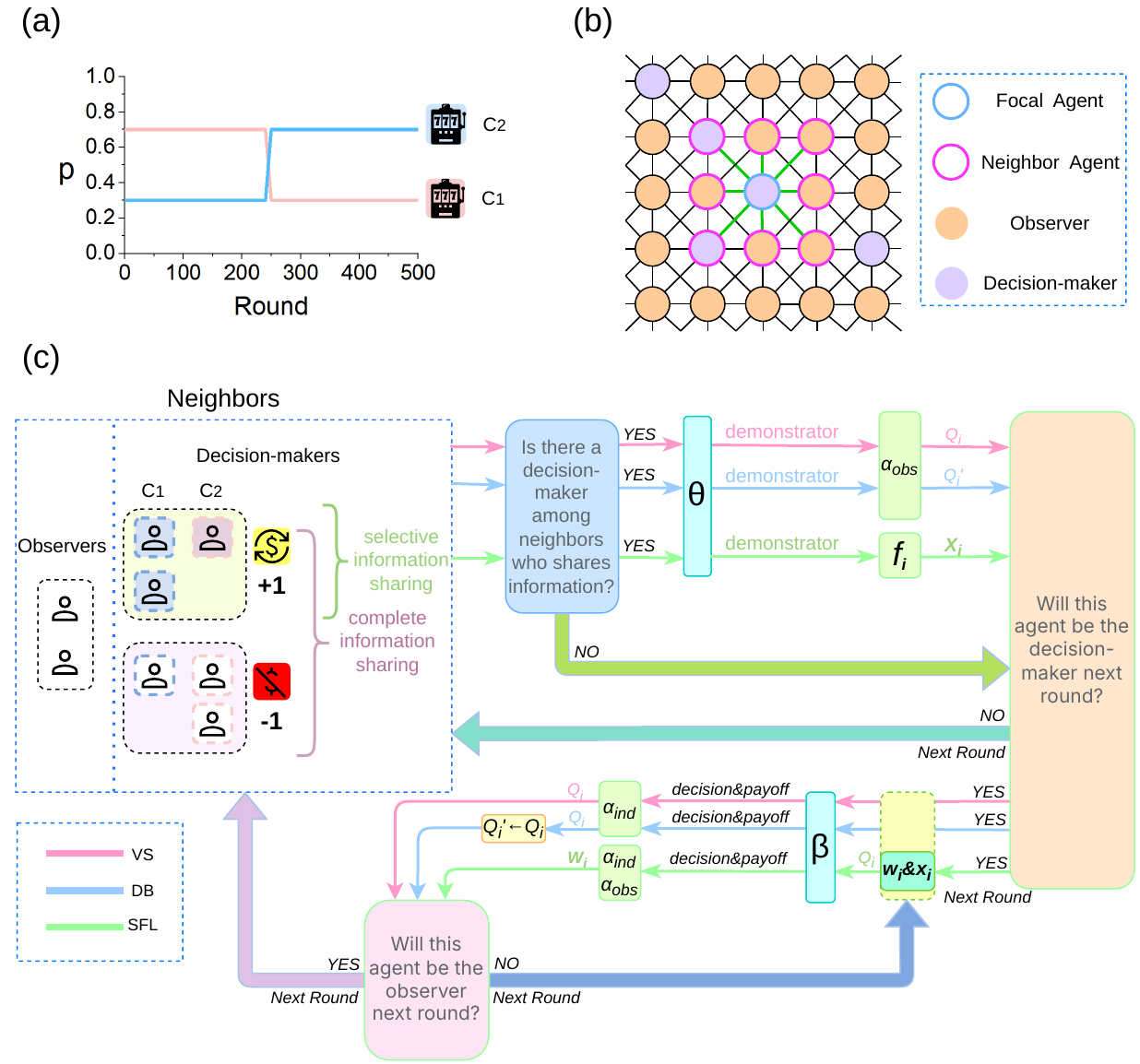} 
		\caption{\textbf{Model architecture.} (a) Non-stationary two-armed bandit task. The simulation runs for $T=500$ rounds, with a reversal of reward probabilities at the midpoint, $T/2$. Option $C_1$ (pink) has a high reward probability of $0.7$ in the first half and a low one of $0.3$ in the second; option $C_2$ (blue) shows the opposite pattern. (b) Square lattice and neighborhood structure. Circles represent agents, and lines indicate pairwise connections. Purple nodes are decision-makers, while orange nodes are observers. The focal agent (blue border) and its eight neighbors (magenta borders) form a Moore neighborhood, defining the local interaction range. (c) Decision rules of the three strategies---VS (pink), DB (blue), and SFL (green)---illustrated for a focal agent in an agent-based model. Large arrows denote the pipeline shared by all strategies. For illustration, the focal agent is taken as an observer, and its local neighborhood contains 2 observers and 6 decision-makers. Among the decision-makers, yellow boxes indicate positive rewards ($+1$), and pink boxes indicate negative rewards ($-1$). Under complete sharing, all decision-makers disclose their chosen options, and observers treat every disclosed choice as a positive social cue. Under selective sharing, only decision-makers with positive rewards disclose their chosen options; observers therefore see a pool biased toward positively rewarded choices. The three strategies differ in how the observed social signal is integrated into the agent's internal valuation.}
		\label{fig1:model}
	\end{figure*}
	
	We model collective decision-making in a dynamic uncertain environment, formulated as a non-stationary two-armed bandit task~\cite{44}. The environment returns binary rewards $R\in\{+1,-1\}$, where $+1$ indicates success and $-1$ indicates failure. The environment switches between two states every $T_{\text{flip}}$ rounds. In the first state, option $C_1$ is optimal: it yields $R=+1$ with probability $p_{\text{high}}$ and $R=-1$ with probability $p_{\text{low}}=1-p_{\text{high}}$, while $C_2$ has the reversed reward probabilities. The two options swap their roles in the second environmental state. With the default $T_{\text{flip}}=T/2$, this setup corresponds to a single reversal at the midpoint of a $T$-round simulation run; shorter switching periods produce the cyclic reversals examined in Sec.~III E and Appendix~\ref{sec:appendix_flip}.
	
	Each decision-maker receives an independent reward, which depends only on its selected option and the current environmental state. Rewards are independent of agent identity and of the choices made by other agents. Observers receive no environmental reward in that round and can only use the choices disclosed by neighboring decision-makers~\cite{15}. Observers do not directly observe the realized rewards of decision-makers. Under complete sharing, all decision-makers disclose their chosen options, and observers treat every disclosed choice as a positive social cue when constructing pseudo-rewards. Under selective sharing, only decision-makers with $R=+1$ disclose their chosen options, so the disclosed pool is already filtered by positive outcome. In both regimes, the social update uses only the sampled choice identity; the realized reward itself never enters the social update. The social pseudo-rewards used by VS and DB are constructed internally by observers from sampled disclosed choices and are distinct from the true environmental reward $R$.
	
	The population consists of $N=L^2$ agents arranged on an $L\times L$ square lattice with periodic boundary conditions. Each agent occupies one lattice node and interacts within its Moore neighborhood (eight nearest neighbors)~\cite{37}. Agent $i$ maintains value estimates $Q_i(C_k)$. For VS and DB, these values are stored in a lookup table; for SFL, $Q_i(C_k)$ is computed from a weight vector. DB additionally maintains a private working copy $Q'_i(C_k)$. All value estimates and working copies are initialized to zero, as are the SFL sample counters $m(C_k)$ and the SFL weight vector $\bm{W}_i=\bm{0}$. Each simulation round proceeds in three sequential stages: role assignment, action selection, and social observation.
	
	At the start of every round, a total of $\lfloor\rho N\rfloor$ agents are sampled uniformly without replacement to serve as decision-makers, where $\rho\in(0,1]$ denotes the fraction of decision-makers and the remaining $N-\lfloor\rho N\rfloor$ agents act as observers. Roles are reassigned independently each round, so an agent may be a decision-maker in one round and an observer in the next. Only decision-makers act, receive the environmental reward $R$, and may disclose their choices in that round. Observers do not act and are not observed as demonstrators in that round, but they may learn from choices disclosed by neighboring decision-makers. Decision-makers cannot observe others in the same round, so an agent never performs both an individual update and a social update within a single round. Throughout, ``the proportion of agents choosing $C_1$'' refers to the fraction of that round's decision-makers who selected $C_1$; observers do not choose in that round.
	
	All agents use the same softmax rule for action selection~\cite{43}. For VS and SFL, choice probabilities are computed from the core value estimates $Q_i(C_k)$. For DB, probabilities are computed from the working copy $Q'_i(C_k)$, which allows social information to bias the current action without permanently altering the core valuation. Given the relevant value estimates, the probability of choosing $C_k$ reads
	\begin{equation}
		\pi_i(C_k)=\frac{\exp(\beta Q_i(C_k))}{\sum_{j\in\{1,2\}}\exp(\beta Q_i(C_j))},
		\label{eq:softmax}
	\end{equation}
	where $\beta$ (inverse temperature) controls action stochasticity~\cite{43}. For DB, $Q_i$ in Eq.~\eqref{eq:softmax} stands for $Q'_i$; for SFL, $Q_i(C_k)=\bm{W}_i\cdot\bm{X}(C_k)$, defined below.
	
	For VS and DB, the long-run core $Q$-values follow a Rescorla--Wagner-style delta rule~\cite{42,59}, with a contrastive counterfactual term for the unchosen option. When agent $i$ acts as a decision-maker, selects $C_k$, and receives reward $R$, the updates are
	\begin{align}
		Q_i(C_k) &\leftarrow Q_i(C_k)+\alpha_{\text{ind}}(R-Q_i(C_k)), \label{eq:rw_update_c}\\
		Q_i(C_{\bar{k}}) &\leftarrow Q_i(C_{\bar{k}})+\alpha_{\text{ind}}(-R-Q_i(C_{\bar{k}})), \label{eq:rw_update_cbar}
	\end{align}
	where $\alpha_{\text{ind}}$ denotes the self-learning rate. The unchosen option is updated with $-R$ to preserve relative contrast between the two alternatives. This $-R$ is a contrastive counterfactual term and does not represent a reward actually received by the unselected option. Consistent with this convention, the social updates below assign a fixed value $-1$ to the non-sampled alternative option, whether that option was never chosen by any neighbor or its negative outcome was withheld. SFL adopts a linear function approximation framework and does not use the Rescorla--Wagner rule; its learning mechanism is detailed later.
	
	After decision-makers act and disclose their choices, observers perform social learning. An observer tallies choices from its decision-maker neighbors (Fig.~\ref{fig1:model}c). Under complete sharing, every decision-maker discloses its chosen option and contributes one count to that option. Under selective sharing, a decision-maker's choice is disclosed \textit{only if} it yields a positive reward ($R=+1$); negative outcomes ($R=-1$) remain hidden. Tallied frequencies are therefore biased toward positively rewarded choices.
	
	The observer then samples a demonstrator's choice using a popularity-weighted rule. Let $n_{C_k}$ be the number of tallied neighbors that selected $C_k$. The sampled option equals $C_k$ with probability
	\begin{equation}
		\text{Prob}(C_k)=\frac{n_{C_k}^{\theta}}{\sum_{j\in\{1,2\}} n_{C_j}^{\theta}},
		\label{eq:popularity}
	\end{equation}
	where $\theta$ is the conformity exponent ($\theta=1$: proportional sampling; $\theta>1$: majority bias)~\cite{15}. Each observer draws at most one demonstrator's choice per observation round. If $n_{C_1}+n_{C_2}>0$, exactly one option is sampled; multiple samples are never aggregated within a single round. If $n_{C_1}=n_{C_2}=0$, no social learning occurs and accumulated statistics remain unchanged. Only the identity of the sampled option is used; the demonstrator's identity is irrelevant. For VS and DB, the non-sampled alternative is then assigned $-1$ by convention. Conformity therefore acts purely as a sampling bias shared by all three strategies: $\theta$ does not appear in any value or weight update equation. This separation is important: conformity shapes which social evidence an agent sees, but not how that evidence is integrated into learning.
	
	VS and DB interpret the sampled option as a pseudo-reward: the sampled option $C_k$ receives $+1$, and the non-sampled alternative $C_{\bar{k}}$ receives $-1$, modulated by the observational learning rate $\alpha_{\text{obs}}$~\cite{13,15}. This pseudo-reward magnitude is fixed and independent of the disclosed outcome. VS and DB differ only in which quantity is updated:
	\begin{align}
		Q^{\star}_i(C_k) &\leftarrow Q^{\star}_i(C_k)+\alpha_{\text{obs}}\bigl(1-Q^{\star}_i(C_k)\bigr), \label{eq:pseudo_update_c}\\
		Q^{\star}_i(C_{\bar{k}}) &\leftarrow Q^{\star}_i(C_{\bar{k}})+\alpha_{\text{obs}}\bigl(-1-Q^{\star}_i(C_{\bar{k}})\bigr), \label{eq:pseudo_update_cbar}
	\end{align}
	where $Q^{\star}_i=Q_i$ for VS and $Q^{\star}_i=Q'_i$ for DB.
	
	For VS, the pseudo-reward update modifies the core $Q_i$ values. Social and individual experience are thus merged into a single valuation without a separate social buffer; the resulting value persists until overwritten by later updates.
	
	For DB, social pseudo-rewards are written into the working copy $Q'_i$, while the core $Q_i$ is updated exclusively from direct individual experience via Eqs.~\eqref{eq:rw_update_c}--\eqref{eq:rw_update_cbar}. The working copy $Q'_i$ accumulates social pseudo-rewards across observation rounds between two successive decision turns of the agent. Once the decision-maker stage is complete---action, reward, and core update---$Q'_i$ is reset to the newly updated core $Q_i$, erasing all accumulated social bias:
	\begin{equation}
		Q'_i(C_k) \leftarrow Q_i(C_k) \quad \text{for } k \in \{1, 2\}.
		\label{eq:db_reset}
	\end{equation}
	If an agent is selected as a decision-maker on two consecutive rounds, no observation phase occurs between them, and $Q'_i$ is simply reset to $Q_i$ at each decision round.
	
	SFL differs from VS and DB in representation and in when social information is integrated. It does not maintain a $Q$-lookup table. Instead, each agent $i$ maintains a weight vector $\bm{W}_i=(w_{i,1},w_{i,2},w_{i,\text{social}})$. For each option $C_k$, the agent constructs a feature vector encoding both option identity and current social popularity:
	\begin{align}
		\bm{X}(C_1)&=\bigl(1,\,-1,\,2(f_i(C_1)-\tfrac12)\bigr)^\top, \label{eq:feature1}\\
		\bm{X}(C_2)&=\bigl(-1,\,1,\,2(f_i(C_2)-\tfrac12)\bigr)^\top, \label{eq:feature2}
	\end{align}
	where the third component $2(f_i(C_k)-\tfrac12)$ carries the social signal and lies in $[-1,1]$, comparable in scale to the identity features $\pm1$.
	
	SFL operates in two phases. During rounds in which it acts as an observer, an SFL agent only accumulates social statistics while keeping $\bm{W}_i$ fixed. Let $m(C_k)$ denote the number of sampled demonstrator choices equal to $C_k$ since the agent's most recent decision turn. The empirical share of sampled demonstrators choosing $C_k$ is $f_i(C_k)=m(C_k)/[m(C_1)+m(C_2)]$. If $m(C_1)+m(C_2)=0$ (no observations collected since the last decision, for instance when the agent is selected as a decision-maker in two consecutive rounds), we set $f_i(C_1)=f_i(C_2)=\tfrac12$. The social feature then vanishes, so the gradient contribution to $w_{i,\text{social}}$ is zero. Samples are drawn with probability proportional to $n_{C_k}^{\theta}$ (Eq.~\eqref{eq:popularity}). Whereas VS and DB use individual sampled demonstrator choices to construct pseudo-rewards, SFL aggregates these draws into the empirical proportion $f_i(C_k)$. This finite-sample proportion is subject to random sampling noise, but its expectation matches the sampling probability given in Eq.~\eqref{eq:popularity}.
	
	During a decision round, the agent computes $Q_i(C_k)=\bm{W}_i\cdot\bm{X}(C_k)$ using its current $\bm{W}_i$ and $f_i$, selects an action via the softmax rule, and, after receiving reward $R$, updates its weights as
	\begin{equation}
		\bm{W}_i\leftarrow \bm{W}_i+\bm{\alpha}\,(R-Q_i(C_k))\,\bm{X}(C_k),
		\label{eq:sfl_update}
	\end{equation}
	where $\bm{\alpha}=(\alpha_{\text{ind}},\alpha_{\text{ind}},\alpha_{\text{obs}})$ assigns separate learning rates to identity and social features. Because $Q_i$ is linear in $\bm{W}_i$, this update implements gradient descent on the squared prediction error, with separate learning rates for identity and social features. The feature vector is evaluated for the chosen action using the same $f_i$ that informed action selection. Immediately after this weight update, $m(C_1)$ and $m(C_2)$ are reset to zero, so the next observation window starts empty. In this framework, the agent dynamically learns the relative reliability of social versus individual information.
	
	The three strategies can be compactly distinguished by the lifetime of social information:
	\begin{itemize}
		\item VS writes social information directly into the core $Q_i$, where it persists until overwritten by later value updates;
		\item DB stores social information in $Q'_i$, which is reset to $Q_i$ at every decision turn;
		\item SFL keeps social evidence only in the current window's $f_i(C_k)$, which is cleared after each decision cycle; only a single learned scalar $w_{i,\text{social}}$ persists, so SFL forgets the raw evidence but retains its learned weighting of social information.
	\end{itemize}
	
	We next describe the degenerate limiting cases. When $\alpha_{\text{obs}}=0$, pseudo-reward updates are disabled. VS reduces to pure self-learning, and DB's working copy always equals the core value, so DB also reduces to pure self-learning. For SFL, the social weight $w_{i,\text{social}}$ stops evolving, and only the identity-feature weights $w_{i,1},w_{i,2}$ are updated from individual rewards. Since $w_{i,\text{social}}$ is initialized at zero and no longer evolves, the social feature does not contribute to $Q_i$, and SFL reduces to self-learning on the identity features.
	
	When $\alpha_{\text{ind}}=0$, VS agents update their core $Q_i$ exclusively through social pseudo-rewards, as individual Rescorla--Wagner updates are suppressed. For DB, the core $Q_i$ is never updated; only $Q'_i$ accumulates social pseudo-rewards during observation rounds. The agent relies on this socially biased $Q'_i$ to select its action on its decision turn. Following the decision stage (action selection and reward reception), $Q'_i$ is reset to the fixed core $Q_i$ (Eq.~\eqref{eq:db_reset}), erasing all previously accumulated social information. For SFL, $\alpha_{\text{ind}}=0$ freezes the identity-feature weights $w_{i,1}$ and $w_{i,2}$, while $w_{i,\text{social}}$ may still evolve if $\alpha_{\text{obs}}>0$. If both $\alpha_{\text{ind}}$ and $\alpha_{\text{obs}}$ equal zero, all strategies reduce to a non-learning baseline with no valuation updates.
	
	Unless otherwise specified in parameter sweeps, the default parameters are $T_{\text{flip}}=250$, $L=100$ ($N=10{,}000$), $\rho=0.2$, $\alpha_{\text{ind}}=0.1$, $\alpha_{\text{obs}}=0.1$, $\beta=2.5$, and $p_{\text{high}}=0.7$. For all evolutionary curves and summary statistics reported below, $\theta$ takes the values $1$, $2$, $5$, and $10$, respectively; for all spatial snapshots and heatmaps, $\theta=10$ is used uniformly. For all results reported below except Fig.~\ref{fig7:lag}, each parameter combination is simulated over $T=500$ rounds and repeated for 10 independent realizations, and all reported curves and summary statistics are averages over these 10 realizations. This protocol applies to the single-reversal curves (Figs.~\ref{fig2:alpha_obs_C}--\ref{fig5:VS_rho}, \ref{figS1:alpha_obs_S}, \ref{figS5:alpha_obs_C_0.6}--\ref{figS8:SFL_alpha_ind}, \ref{figS10:alpha_ind_0.6}--\ref{figS12:beta_SFL}, and \ref{figS15:DB_rho}--\ref{figS16:SFL_rho}), the cyclic-reversal curves (Fig.~\ref{fig6:VS_flip} and Figs.~\ref{figS18:DB_flip}--\ref{figS19:SFL_flip}), and the observer statistics (Figs.~\ref{fig:obs_dist} and \ref{fig:homogeneity}). Spatial snapshots and heatmaps (Figs.~\ref{figS2:spatial_VS}--\ref{figS4:q_diff}, \ref{figS9:VS_alpha_ind_spatial}, \ref{figS13:beta_VS_spatial}--\ref{figS14:beta_VS_DB_spatial}, and \ref{figS17:spatial_VS_rho}) are taken from representative single realizations run under the same protocol with $\theta=10$. Fig.~\ref{fig7:lag} uses a separate protocol, described in Sec.~III E and in its caption: for each condition (strategy, sharing regime, $\theta$, flip period), 10 independent realizations are run, each containing 100 environmental reversals, with $\theta$ again taking the values $1$, $2$, $5$, and $10$. The robustness of the reported patterns is further checked with reduced reward contrast in Appendices A and B, using the same protocol.

	\section{Results}
	
	We first examine how the observational learning rate $\alpha_{\text{obs}}$ affects the collective dynamics of the three strategies: VS, DB, and SFL.
	
	\subsection{Response to Observational Learning Rate}
	
	\begin{figure*}[t]
		\centering
		\includegraphics[width=1\textwidth]{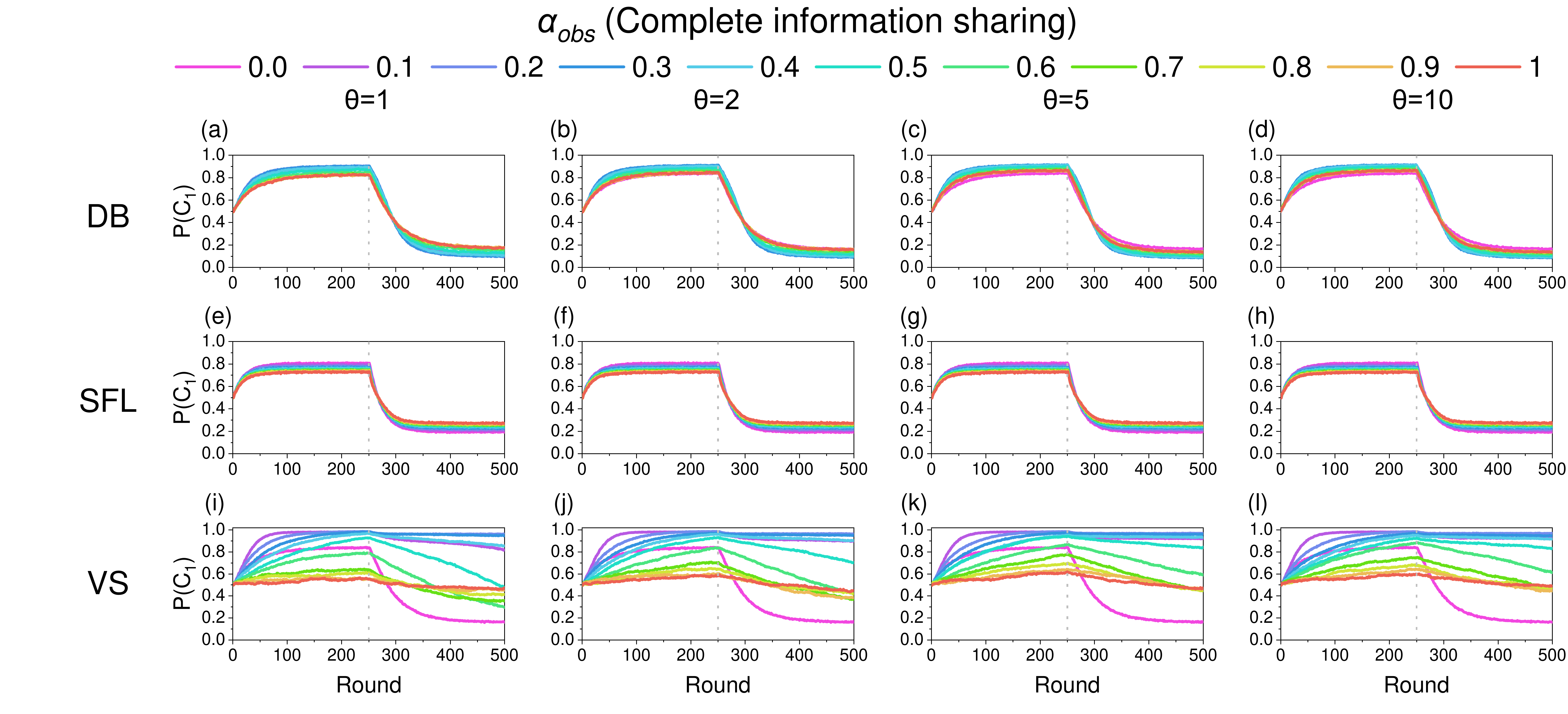}
		\caption{\textbf{Performance of DB, SFL, and VS across observational learning rate $\alpha_{\text{obs}}$ (ranging from $0.0$ to $1.0$) under complete sharing.} Each subplot shows the proportion of agents choosing $C_1$ over 500 rounds, averaged over 10 independent realizations. The vertical dashed line marks the environmental reversal at $T/2$. Different colored curves represent different $\alpha_{\text{obs}}$ values. Rows correspond to strategies: (a)--(d) DB, (e)--(h) SFL, (i)--(l) VS. Columns, from left to right, correspond to $\theta=1$, $2$, $5$, and $10$. DB exhibits an inverted-U pattern with optimal performance at $\alpha_{\text{obs}} \approx 0.2$--$0.3$, where too little social information limits convergence while too much amplifies single-observation noise; SFL shows a monotonic decline with increasing $\alpha_{\text{obs}}$, because feature competition inherent to its multi-feature learning architecture progressively suppresses the relative contribution of the social feature to $Q_i$; VS displays a non-monotonic profile with severe lock-in near $\alpha_{\text{obs}}=0.3$ while at higher values the lock-in is broken by observation noise even though tracking quality there falls below the self-learning baseline, because pseudo-rewards entrench the old preference at moderate rates but excessive noise fragments the population at high rates.}
		\label{fig2:alpha_obs_C}
	\end{figure*}
	
	Under complete sharing, the three strategies exhibit distinctly different responses to $\alpha_{\text{obs}}$, as shown in Fig.~\ref{fig2:alpha_obs_C}. Each strategy is presented in a separate row, and the four subplots in each row correspond to $\theta=1$, $2$, $5$, and $10$. Throughout the subsequent analyses, varying $\theta$ does not change the reported qualitative patterns; its quantitative effects and the mechanism underlying this insensitivity are discussed in Sec.~\ref{sec:theta}. We refer to the maximum and minimum proportions of agents choosing $C_1$ before and after reversal as the pre-reversal peak and the post-reversal trough, respectively.
	
	At $\alpha_{\text{obs}}=0$, DB reduces to pure self-learning, with agents relying solely on direct experience (Figs.~\ref{fig2:alpha_obs_C}a--~\ref{fig2:alpha_obs_C}d). At $\alpha_{\text{obs}}=0.1$, convergence improves substantially. The optimal range lies between $0.2$ and $0.3$, where the population converges rapidly during the stable phase and recovers swiftly after reversal. Beyond this range, tracking ability gradually declines and, at $\alpha_{\text{obs}}=1.0$, the aggregate tracking performance drops below the level of the $\alpha_{\text{obs}}=0$ baseline. The two endpoints are, however, mechanistically distinct. At $\alpha_{\text{obs}}=0$ agents learn from genuine experience only, whereas at $\alpha_{\text{obs}}=1.0$ the working copy is set during each observation round by the most recent sampled choice ($+1$ for it and $-1$ for the alternative), because the learning rate equals one. What degrades the collective outcome at the high end is therefore not accumulated bias but single-observation noise. In the intermediate range, the robustness originates from the strict separation of core and working $Q$-values: social observations modulate only the working copy $Q'_i$, leaving the core $Q_i$ untouched. This design prevents the accumulation of erroneous consensus. The lattice topology further supports this robustness by confining social influence to local neighborhoods, providing a temporal buffer for individual experiential updates. The opposite occurs when $\alpha_{\text{obs}}$ is excessively high: the working copy is then strongly perturbed by single-observation noise, which induces large fluctuations in decision bias.
	
	At $\alpha_{\text{obs}}=0$ (Figs.~\ref{fig2:alpha_obs_C}e--~\ref{fig2:alpha_obs_C}h), SFL reduces to self-learning: the social weight $w_{i,\text{social}}$ does not update and remains at its initial value of zero, so the social feature does not contribute to $Q_i$. Only the identity-feature weights $w_{i,1}$ and $w_{i,2}$ are updated through $\alpha_{\text{ind}}$. As $\alpha_{\text{obs}}$ increases, SFL exhibits a monotonic decline: higher $\alpha_{\text{obs}}$ yields a lower pre-reversal peak during the stable phase and higher residual old-option preference after reversal. This pattern arises from feature competition: higher $\alpha_{\text{obs}}$ makes the social-weight update more sensitive to noisy local social frequencies, while the identity features provide a more stable reward signal. The learned social weight therefore does not translate into a reliable consensus advantage and mainly injects noise into $Q_i$. However, for $\alpha_{\text{obs}}>0$, SFL cannot fully approximate pure self-learning, because previously accumulated social-frequency deviations have already entered the $Q$-value estimates. The resulting valuation bias persists even after the social feature's relative contribution has become small. Notably, the monotonic trend of SFL remains nearly identical under both complete and selective sharing, because the feature competition mechanism places the structural bottleneck on the relative contribution of the social feature rather than on the quality of the social signal input.
	
	VS presents a non-monotonic profile, in contrast to the previous two strategies (Figs.~\ref{fig2:alpha_obs_C}i--~\ref{fig2:alpha_obs_C}l). With moderate social information ($\alpha_{\text{obs}}=0.1$--$0.3$), VS exhibits substantial improvement in convergence efficiency. However, this efficient consensus comes at the cost of severe lock-in: after environmental reversal, the population remains trapped in the old preference, with the degree of lock-in intensifying over the range $\alpha_{\text{obs}}\in[0.1,0.3]$. At $\alpha_{\text{obs}}=0.1$, VS shows a small initial decline after reversal followed by lock-in; at $\alpha_{\text{obs}}=0.2$--$0.3$, the decline is negligible and the population locks almost immediately, with the residual fraction reaching about $0.95$ at $\alpha_{\text{obs}}=0.3$. The underlying mechanism is twofold. First, within this range, $\alpha_{\text{obs}}$ drives the population toward a deeply synchronized consensus during the stable phase. Second, VS permanently writes each sampled option into the $Q$-values as a pseudo-reward, even when the sample was a failure. The pseudo-reward mechanism ignores outcome information entirely: it assigns $+1$ to whichever option is sampled and $-1$ to the non-sampled alternative. Under complete sharing, where observers cannot see realized rewards, a failed choice of the old option is therefore socially reinforced exactly like a successful one; failed choices carry no information that $C_1$ should be avoided.
	
	As $\alpha_{\text{obs}}$ increases beyond this peak, lock-in weakens in the sense that the residual fraction of the old option decreases, but the population becomes spatially fragmented: some regions remain trapped in the old preference while others are driven by observation noise. A high learning rate amplifies fluctuations caused by failed choices in the observational signal. Under complete sharing, failed choices of the old option are publicly disclosed. As $\alpha_{\text{obs}}$ increases, this failure-driven positive updating is sharply amplified, preventing the population from forming a globally stable consensus before reversal, while paradoxically preserving behavioral diversity that supports exploration. However, when $\alpha_{\text{obs}} \ge 0.7$, these perturbations completely overwhelm the social signal, causing decision quality to deteriorate considerably and overall adaptability to fall below the pure self-learning baseline.
	
	Relative to complete sharing, selective sharing substantially alters the above picture (see Appendix~\ref{sec:appendix_alpha_obs}). In this regime, for the default $\alpha_{\text{ind}}=0.1$, neither VS nor DB exhibits lock-in; both show monotonically improving performance as $\alpha_{\text{obs}}$ increases. Selective sharing filters social signals by transmitting only positively rewarded choices, thereby transforming the role of $\alpha_{\text{obs}}$ from amplifying noise to accelerating clean social signals. Before reversal, it accelerates the formation of correct consensus; after reversal, it amplifies the signals from explorers who chose the new optimum and were positively rewarded, driving the population's reorientation. This achieves a level of adaptive reliability not attainable under complete sharing. SFL performs nearly identically under both sharing regimes, retaining its monotonic declining trend, as it already does in well-mixed groups~\cite{15}. Additional results, including spatial snapshots, heatmaps of value differences, and robustness checks with reduced reward contrast, are provided in Appendix~\ref{sec:appendix_alpha_obs}.
	
	\begin{figure*}[t]
		\centering
		\includegraphics[width=1\textwidth]{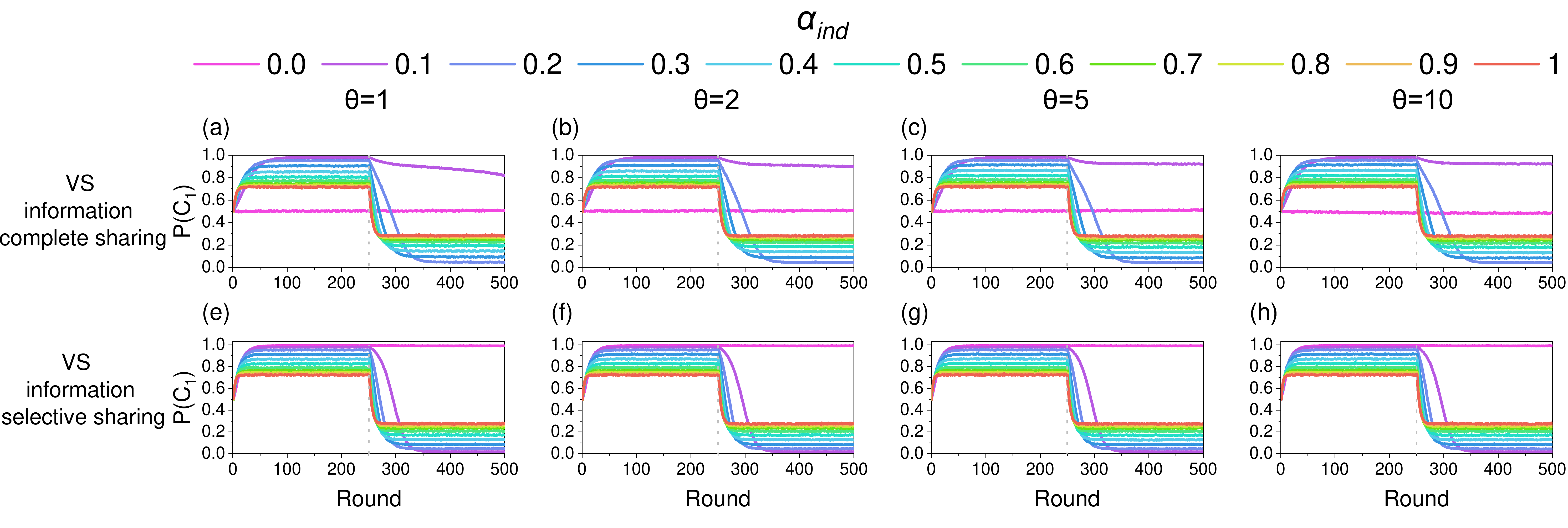}
		\caption{\textbf{Performance of VS across self-learning rate $\alpha_{\text{ind}}$ (ranging from $0.0$ to $1.0$) under complete and selective sharing.} Each subplot shows the proportion of agents choosing $C_1$ over 500 rounds, averaged over 10 independent realizations. The vertical dashed line marks the environmental reversal at $T/2$. Different colored curves represent different $\alpha_{\text{ind}}$ values. Rows correspond to a sharing regime: (a)--(d) complete sharing, (e)--(h) selective sharing. Columns, from left to right, correspond to $\theta=1$, $2$, $5$, and $10$. VS exhibits three distinct regimes as $\alpha_{\text{ind}}$ increases. At $\alpha_{\text{ind}}=0$, agents cannot update $Q_i$-values from genuine rewards: under complete sharing the proportion of agents choosing $C_1$ fluctuates around $0.5$, whereas under selective sharing the population remains permanently locked to the old option $C_1$. At $\alpha_{\text{ind}}=0.1$, weak individual updates enable rapid pre-reversal convergence, but the persistent influx of pseudo-rewards for $C_1$ overwhelms individual corrections after reversal under complete sharing, keeping the residual proportion above $0.8$; under selective sharing, by contrast, the population is already capable of switching, and further increases in $\alpha_{\text{ind}}$ accelerate switching at the cost of lower pre-reversal peaks and shallower post-reversal recovery. For $\alpha_{\text{ind}}\ge0.2$, genuine experience dominates $Q_i$-value updates, so the two sharing regimes yield nearly the same pre-reversal peaks and post-reversal troughs.}
		\label{fig3:VS_alpha_ind}
	\end{figure*}
	
	\subsection{Response to Self-Learning Rate}
	
	Having examined $\alpha_{\text{obs}}$, we now turn to the self-learning rate $\alpha_{\text{ind}}$, which governs how agents update their core valuations from direct experience. The interplay between $\alpha_{\text{ind}}$ and $\alpha_{\text{obs}}$ is critical in non-stationary environments: a slow $\alpha_{\text{ind}}$ delays adaptation to environmental changes, while a fast $\alpha_{\text{ind}}$ may cause agents to overfit to recent local experience and amplify sampling noise. We systematically vary $\alpha_{\text{ind}}$ to examine how the balance between self-learning and social learning shapes collective decision-making on the square lattice. The two learning rates define complementary limits. At $\alpha_{\text{obs}}=0$ social updating is eliminated, while self-learning continues for VS and DB and for the identity features of SFL. At $\alpha_{\text{ind}}=0$ individual experience is disabled for VS and DB, forcing them to rely entirely on social pseudo-rewards; SFL, by contrast, freezes only its identity-feature weights and can still adapt its social weight.
	
	DB and SFL exhibit broadly similar behavioral patterns as a function of $\alpha_{\text{ind}}$ in both sharing regimes (see Appendix~\ref{sec:appendix_alpha_ind}), yet SFL consistently has lower pre-reversal peaks and shallower post-reversal recovery than DB. This discrepancy stems from the feature competition mechanism: non-social feature weights grow progressively with self-learning, gradually suppressing the relative contribution of the social-frequency feature to $Q_i$. Consequently, the amplification of social information in SFL is less stable and persistent than the working-copy bias in DB across all $\alpha_{\text{ind}}$ values.
	
	When $\alpha_{\text{ind}}=0$, DB reduces to choices driven by social frequency with no cross-decision memory: the core valuation $Q_i$ does not update, and the working copy $Q'_i$ is reset after each decision round. In complete sharing, the proportion of agents choosing $C_1$ exhibits weak random fluctuations around $0.5$. In selective sharing, $Q'_i$ is driven by positive bias each round, rising before reversal and declining smoothly afterward, yielding limited instantaneous tracking that is the weakest case among the selective-sharing settings. SFL, by contrast, accumulates social statistics across observation rounds within each decision cycle; these accumulated counts $m(C_k)$, and hence $f_i(C_k)$, are reset after each decision round, and only the persistent social weight $w_{i,\text{social}}$ survives across decision rounds. The identity-feature weights $w_{i,1}$ and $w_{i,2}$ are frozen, while $w_{i,\text{social}}$ may still adapt if $\alpha_{\text{obs}}>0$. For DB and SFL, the qualitative pattern is consistent across both sharing regimes once $\alpha_{\text{ind}}\ge 0.1$: higher $\alpha_{\text{ind}}$ leads to lower pre-reversal peaks and shallower post-reversal recovery. The underlying mechanism is local sampling noise: agents on a square lattice experience only local rewards, and a high $\alpha_{\text{ind}}$ makes their $Q_i$-values overfit to finite samples. After reversal, an agent that happens to encounter occasional failures of the new optimal option will markedly depress the $Q_i$-value for that option, thereby suppressing the transmission of the individually corrected choice.
	
	VS exhibits a different and regime-dependent response. In complete sharing (Figs.~\ref{fig3:VS_alpha_ind}a--~\ref{fig3:VS_alpha_ind}d), VS displays three distinct regimes as $\alpha_{\text{ind}}$ increases. At $\alpha_{\text{ind}}=0$, agents cannot update $Q_i$-values from genuine rewards. Only observers receive pseudo-reward updates, and because local tallies in a population close to $0.5$ are nearly balanced, $+1$ and $-1$ are written to $C_1$ and $C_2$ with almost equal frequency. In our simulations, the resulting drift has no systematic direction, and we did not observe consolidation into local clusters even when $\theta>1$; the proportion of agents choosing $C_1$ stays at a neutral fixed point and fluctuates around $0.5$. At $\alpha_{\text{ind}}=0.1$, weak updates enable rapid pre-reversal convergence, but after reversal the persistent influx of pseudo-rewards for the old option $C_1$ overwhelms individual updates, keeping the residual proportion of agents choosing $C_1$ above $0.8$. For $\alpha_{\text{ind}}\ge 0.2$, real experience begins to dominate $Q_i$-value updates; the two sharing regimes yield nearly the same pre-reversal peaks and post-reversal troughs, indicating that self-learning lifts the system out of the pseudo-reward-dominated locked state. As $\alpha_{\text{ind}}$ increases within this regime, the switching becomes progressively faster while the post-reversal recovery becomes progressively shallower. The two aspects trade off against each other, as illustrated by the spatial snapshots in Appendix~\ref{sec:appendix_alpha_ind}. At $\alpha_{\text{ind}}=0.2$ the reorientation is slow, so that the proportion of agents choosing $C_1$ remains high at round $300$, yet by round $400$ it has attained the most thorough recovery of the four settings. The faster switching at $\alpha_{\text{ind}}=0.5$ and $0.7$, in contrast, leaves a larger residual of the old option once the trajectories settle.
	
	In selective sharing (Figs.~\ref{fig3:VS_alpha_ind}e--~\ref{fig3:VS_alpha_ind}h), $\alpha_{\text{ind}}=0$ leads to permanent lock-in to the old option $C_1$: old-option successes are still disclosed at rate $0.3$, and because old-option decision-makers are locally abundant, they often dominate the local pool of positive disclosures. $C_2$ explorers are rare, so their positive signals remain spatially isolated and cannot reliably reach observers before local $C_1$ positives reinforce the old preference. At $\alpha_{\text{ind}}=0.1$, the population already achieves switching, and further increases in $\alpha_{\text{ind}}$ accelerate switching speed---yet the pre-reversal peaks become lower and the post-reversal recovery becomes shallower. The direction of this effect parallels the DB case discussed above---a faster directional response bought at the cost of a more biased valuation---but its origin differs. Under selective sharing only positively rewarded choices are transmitted, yet every sampled option still receives a fixed pseudo-reward, and for VS these pseudo-rewards are written permanently into the core $Q_i$ rather than into a working copy that is reset at each decision round. The accumulation therefore produces lasting social inertia. The contrast between the two regimes is most striking at low $\alpha_{\text{ind}}$, but in a crossed form. At $\alpha_{\text{ind}}=0$, selective sharing locks the population to $C_1$, whereas complete sharing remains near $0.5$ because positive and negative pseudo-rewards are written with nearly equal frequency. At $\alpha_{\text{ind}}=0.1$, the pattern reverses: complete sharing still locks the population to $C_1$ because persistent pseudo-rewards for the old option overwhelm weak individual corrections, whereas selective sharing already enables switching by filtering out failed choices of the old option. Under complete sharing, genuine experience only begins to dominate for $\alpha_{\text{ind}}\ge 0.2$.
	
	\begin{figure*}[t]
		\centering
		\includegraphics[width=1\textwidth]{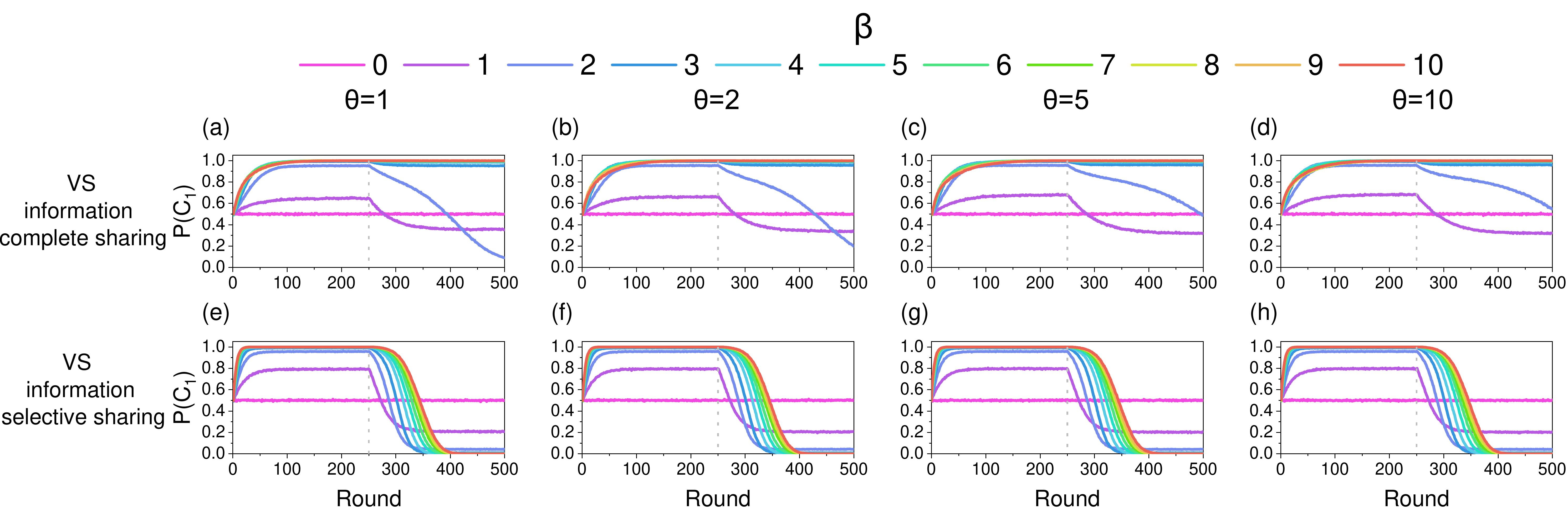}
		\caption{\textbf{Performance of VS across inverse temperature $\beta$ (ranging from $0$ to $10$) under complete and selective sharing.} Each subplot shows the proportion of agents choosing $C_1$ over 500 rounds, averaged over 10 independent realizations. The vertical dashed line marks the environmental reversal at $T/2$. Different colored curves represent different $\beta$ values. Rows correspond to a sharing regime: (a)--(d) complete sharing, (e)--(h) selective sharing. Columns, from left to right, correspond to $\theta=1$, $2$, $5$, and $10$. In complete sharing, higher $\beta$ exacerbates post-reversal lock-in, with $\beta \ge 3$ yielding near-complete freezing in the old preference, because low exploration noise lets the pseudo-reward mechanism of VS rapidly drive the population to a unanimous pre-reversal preference that cannot be overcome after reversal. In selective sharing, higher $\beta$ raises the pre-reversal peak and slows initial switching, but leads to deeper and more complete convergence to the new optimum, because reduced stochastic exploration makes agents less likely to sample $C_2$, delaying the emergence of a correct social signal, yet once such a signal appears it propagates with higher fidelity and less reversion.}
		\label{fig4:VS_beta}
	\end{figure*}
	
	The full set of results for $\alpha_{\text{ind}}$ sweeps, including performance curves of DB and SFL, spatial evolution snapshots of VS, and robustness checks with reduced reward contrast, are provided in Appendix~\ref{sec:appendix_alpha_ind}.
	
	\subsection{Response to Inverse Temperature}
	
	Having examined $\alpha_{\text{ind}}$, we now turn to the role of action stochasticity, controlled by the inverse temperature $\beta$. Unlike $\alpha_{\text{ind}}$ and $\alpha_{\text{obs}}$, which govern the rate of information integration, $\beta$ determines how sensitively actions track existing value differences. A low $\beta$ favors exploration, while a high $\beta$ locks agents into their current preferences.
	
	\begin{figure*}[t]
		\centering
		\includegraphics[width=1\textwidth]{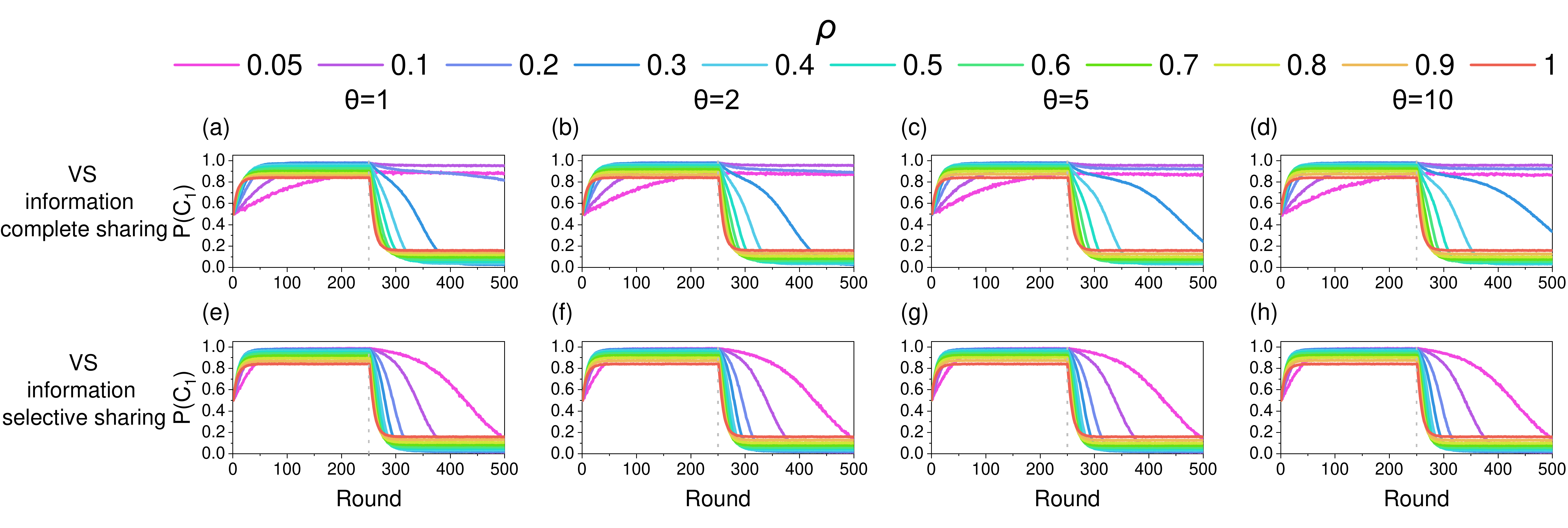}
		\caption{\textbf{Performance of VS across decision-maker proportion $\rho$ (ranging from $0.05$ to $1.0$) under complete and selective sharing.} Each subplot shows the proportion of agents choosing $C_1$ over 500 rounds, averaged over 10 independent realizations. The vertical dashed line marks the environmental reversal at $T/2$. Different colored curves represent different $\rho$ values. Rows correspond to a sharing regime: (a)--(d) complete sharing, (e)--(h) selective sharing. Columns, from left to right, correspond to $\theta=1$, $2$, $5$, and $10$. In complete sharing, a threshold effect emerges: the population fails to reorient after reversal when $\rho < 0.3$, while for $\rho \ge 0.3$ reorientation becomes possible, because sparse decision-makers form isolated local clusters in which persistent pseudo-rewards maintain the old consensus and the choices favoring the new optimum cannot propagate. As $\rho$ increases beyond the threshold, switching becomes faster but the post-reversal recovery becomes shallower, because the amplification provided by observers weakens as decision-makers become dense. In selective sharing, the threshold is eliminated: the population tracks the reversal at all $\rho$ values, because filtering out failed choices of the old option allows the few positive signals from positively rewarded explorers to accumulate without being overwhelmed by old-option noise.}
		\label{fig5:VS_rho}
	\end{figure*}
	
	In complete sharing, VS exhibits strong sensitivity to $\beta$ (Figs.~\ref{fig4:VS_beta}a--~\ref{fig4:VS_beta}d): higher $\beta$ greatly exacerbates post-reversal lock-in. When $\beta$ is large ($\beta \ge 3$), the population becomes nearly frozen in the old preference, with virtually no exploratory transitions observed. This occurs because low exploration noise allows the pseudo-reward mechanism of VS to rapidly drive the population to a unanimous preference around the pre-reversal optimal option $C_1$; once the environment reverses, the entrenched valuation bias cannot be overcome. In selective sharing, however, $\beta$ exerts a qualitatively different effect (Figs.~\ref{fig4:VS_beta}e--~\ref{fig4:VS_beta}h): increasing $\beta$ raises the pre-reversal peak and slows the initial switching response, but ultimately yields deeper and more complete convergence to the new optimum. This speed--depth trade-off arises because high $\beta$ reduces stochastic exploration, delaying the initial detection of the new optimal option $C_2$, but once a correct signal emerges, it propagates with higher fidelity and less reversion. Variations in $\theta$ do not alter these qualitative trends.
	
	Spatial snapshots of VS (Fig.~\ref{figS13:beta_VS_spatial}) reveal the underlying mechanism. In complete sharing, at $\beta=2$, the population switches relatively quickly but leaves substantial residual old-option patches after reversal; at $\beta=5$, lock-in intensifies, with old-option patches occupying nearly the entire network, rendering the population unable to escape the outdated preference. In selective sharing, at $\beta=2$, switching is faster but with some residual old preferences; at $\beta=5$, the wave front advances more slowly, yet ultimately achieves near-complete preference reversal.
	
	In contrast, SFL and DB successfully track environmental changes without exhibiting VS-style lock-in in either sharing regime. SFL (Fig.~\ref{figS12:beta_SFL}) shows the same qualitative trends as DB but with a systematically smaller amplitude due to feature competition. DB (Fig.~\ref{figS11:beta_DB}) improves consistently with increased $\beta$ across both sharing regimes: the separation of core and working values prevents social information from directly affecting long-term valuations, and the lower action stochasticity at high $\beta$ keeps both the individual reward signal and the social working copy comparatively clean. The spatial contrast between VS and DB at $\beta=10$ in complete sharing (Fig.~\ref{figS14:beta_VS_DB_spatial}) further confirms this mechanistic difference: VS remains frozen in the old preference with virtually no reorientation, while DB exhibits a coherent wave-like transition from $C_1$ to $C_2$, achieving near-complete switching by round 400. The relevant analysis is provided in Appendix~\ref{sec:appendix_beta}.
	
	\subsection{Response to Decision-Maker Proportion}
	
	Having examined $\beta$, we now turn to the decision-maker proportion, $\rho$, and ask how it affects collective adaptation. In spatial networks, $\rho$ controls the density of active information sources; observers can learn only when at least one decision-maker lies within their Moore neighborhood. This parameter therefore determines the spatial reach and continuity of social influence, with consequences that differ qualitatively across strategies and sharing regimes.
	
	For VS, the response to $\rho$ differs sharply between the two sharing regimes. In complete sharing, a clear threshold effect emerges: the population fails to achieve effective post-reversal reorientation when $\rho < 0.3$ (Figs.~\ref{fig5:VS_rho}a--~\ref{fig5:VS_rho}d). At $\rho=0.1$, the old option $C_1$ remains locked near $1.0$ throughout the second half, with only marginal decline. This failure arises from the spatial sparsity of decision-makers: when only 10\% of agents act, a substantial fraction of observers have no decision-maker neighbors and thus receive no social information. The local clusters of decision-makers, each surrounded by eight neighbors, are isolated from one another. The choices of the few agents who have switched to $C_2$ cannot propagate across the lattice, and the persistent pseudo-rewards generated by VS within these isolated clusters maintain the old consensus indefinitely. When $\rho$ increases to $0.3$, the density of decision-makers becomes sufficient to create overlapping local neighborhoods, enabling gradual spatial diffusion of choices favoring $C_2$: reorientation is still partial at round 300 but essentially complete by round 400, and it is the most thorough recovery among the $\rho$ values examined. As $\rho$ continues to increase, the transition becomes faster, but the final convergence becomes less thorough: higher $\rho$ yields lower pre-reversal peaks and shallower post-reversal recovery. This is because as $\rho$ approaches $1.0$, the system approaches pure self-learning, and the amplification of social signals through observers diminishes. Conversely, within this range, lower $\rho$ produces stronger amplification because decision-makers are rare, generating higher peaks but slower switching. At high $\rho$, social propagation is fast, but individual learning has less time to digest rapidly changing social signals, so the final residual bias is larger.
	
	In selective sharing (Figs.~\ref{fig5:VS_rho}e--~\ref{fig5:VS_rho}h), the threshold effect is eliminated. Across all $\rho$ values from $0.05$ to $1.0$, the population successfully tracks the environmental reversal; what changes with $\rho$ is mainly the speed of recovery. At $\rho=0.05$, the recovery is slow, but the population still exhibits a clear downward trend after reversal, in contrast to the complete-sharing case where $\rho=0.1$ yields complete failure. This occurs because selective sharing filters out failed choices of the old option $C_1$, transmitting only positively rewarded choices. Even when decision-makers are sparse, the few positive signals from agents who have discovered $C_2$ are propagated without being overwhelmed by negative old-option noise; over multiple rounds, these clean social signals gradually accumulate and guide the population toward the new optimum. For $\rho \ge 0.1$, the trend becomes systematic: as $\rho$ increases, the density of positively rewarded signals grows and switching accelerates, but the diminishing amplification by observers makes the post-reversal recovery progressively less thorough (higher residual $C_1$ proportion)---a trade-off similar to that observed in the complete-sharing regime.
	
	DB and SFL both remain robust under varying $\rho$, but differ quantitatively. DB successfully tracks the environmental reversal across all $\rho$ values in both sharing regimes, as its working-copy mechanism prevents the accumulation of persistent bias even when decision-makers are sparse. SFL also tracks the reversal across all $\rho$ values, but its peaks are systematically lower and its post-reversal recovery shallower than that of DB, reflecting the feature competition mechanism discussed previously. Spatial snapshots of VS under complete sharing are also provided in Appendix~\ref{sec:appendix_rho}.
	
	\subsection{Response to Environmental Reversal Frequency}
	
	Having examined $\rho$, we now turn to collective adaptability under cyclic environmental reversals, varying the flip period from 5 to 250 rounds. VS exhibits a unique form of lock-in under complete sharing, while DB and SFL follow a saturating pattern: the amplitude of their tracking response grows with longer flip periods and levels off once each cycle is long enough for full convergence, while their mean proportions remain centered around $0.5$ because agents spend roughly equal time near each option within a cycle. The relevant analysis is provided in Appendix~\ref{sec:appendix_flip}, while Fig.~\ref{fig6:VS_flip} presents the tracking performance and Fig.~\ref{fig7:lag} compares the response lags across all three strategies.
	
	In complete sharing (Figs.~\ref{fig6:VS_flip}a--~\ref{fig6:VS_flip}d), VS exhibits persistent lock-in: at every flip period the proportion of agents choosing the old option $C_1$ stays above $0.5$ throughout the second half. Because VS permanently writes observed choices into $Q_i$-values as positive pseudo-rewards, and complete sharing transmits all actions including failed choices of the old option, observers continuously receive positive reinforcement for the outdated preference. Individual negative feedback from actual failures is insufficient to counteract this persistent social inertia. The population thus displays a directional response to environmental changes but never achieves a complete preference reversal; the flip period modulates only the amplitude of fluctuations, not the above-chance baseline.
	
	\begin{figure*}[t]
		\centering
		\includegraphics[width=1\textwidth]{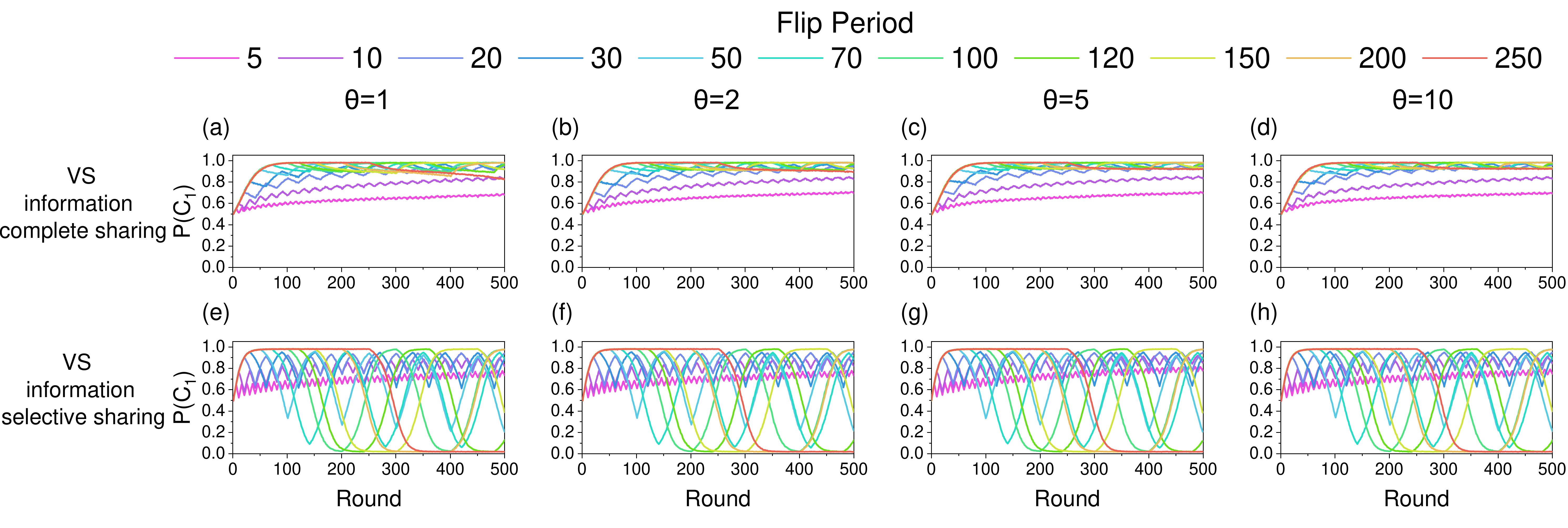}
		\caption{\textbf{Performance of VS across flip periods (ranging from 5 to 250 rounds) under complete and selective sharing.}
			Each subplot shows the proportion of agents choosing $C_1$ over 500 rounds, averaged over 10 independent realizations. Different colored curves represent different flip periods. Rows correspond to a sharing regime: (a)--(d) complete sharing, (e)--(h) selective sharing. Columns, from left to right, correspond to $\theta=1$, $2$, $5$, and $10$. In complete sharing, VS exhibits persistent lock-in, with the proportion of agents choosing $C_1$ remaining above $0.5$ across all flip periods. In selective sharing, three regimes emerge: for periods $\le 30$ rounds, the proportion never falls below $0.5$ after reversal; for periods between $50$ and $120$ rounds, a reversal trend emerges, but the population neither attains its full pre-reversal peak nor completes its post-reversal recovery; for periods exceeding $120$ rounds, the system achieves perfect tracking, with a complete switch after each reversal.}
		\label{fig6:VS_flip}
	\end{figure*}

	In selective sharing (Figs.~\ref{fig6:VS_flip}e--~\ref{fig6:VS_flip}h), the filtering of failed choices transforms the picture, revealing three distinct regimes. For periods $\le 30$ rounds, the accumulation of positively rewarded observations of the new optimal option $C_2$ is insufficient; performance resembles the complete-sharing case, with the proportion never falling below $0.5$ after reversal. For periods between $50$ and $120$ rounds, enough correct experiences accumulate within each cycle to drive a reversal trend, but the population does not attain its full pre-reversal peak or complete its post-reversal recovery; the trend becomes more pronounced as the period lengthens. For periods exceeding $120$ rounds, the system enters a perfect-tracking regime: each cycle provides sufficient time for the population to reach full consensus on the current optimum before the next reversal, and the clean social signals enable an immediate, step-like switch to the new optimum after each reversal.
	
	DB and SFL behave qualitatively differently from VS under cyclic reversals. In both sharing regimes, the mean proportion of DB remains centered around $0.5$ across all flip periods, as social information modulates only the working copy $Q'_i$ without directly updating core $Q_i$-values. Because each cycle is symmetric about the reversal, agents spend comparable time near each option, so the cycle-averaged proportion stays near $0.5$ even as the amplitude on either side grows. Social bias can still transiently affect action selection and thus the reward samples, so this is not equivalent to pure self-learning. As the flip period increases, the amplitude of the population's tracking response gradually increases and stabilizes when the period is sufficiently long for agents to fully converge within each cycle. SFL shows the same saturating pattern but with systematically smaller amplitude due to the feature competition mechanism.
	
	For each condition, we run 10 independent realizations, each containing 100 reversals. After each reversal, we track the proportion of decision-makers choosing the newly advantaged option. The response lag is the round at which this proportion completes its second rise, with the second rise exceeding the first; rises need not be consecutive, and the minimum lag is 2 rounds. If no such second rise occurs within one flip period, the lag is set equal to the flip period, so that reversals without a detected second rise are included in the average rather than discarded. For each realization, we average the lag over its 100 reversals, and the reported value is the mean over the 10 realizations; the error bar denotes $\pm$1 s.d. across realizations. All three strategies exhibit intrinsically low lags of approximately 2--4 rounds in most conditions (as shown in Fig.~\ref{fig7:lag}), because their softmax outputs are directly driven by currently available information: VS updates $Q_i$ immediately upon observation, DB updates the working copy $Q'_i$, and SFL continuously updates its social-frequency statistics during observation and adjusts its feature weights at decision rounds. Under both sharing regimes the lag stays within roughly 2--4 rounds (Figs.~\ref{fig7:lag}a--\ref{fig7:lag}f). Selective sharing transmits only positively rewarded choices, which reduces the social inertia exerted by failed choices of the old option and contributes to the shorter lags of DB and SFL.
	
	\begin{figure*}[t]
		\centering
		\includegraphics[width=0.9\textwidth]{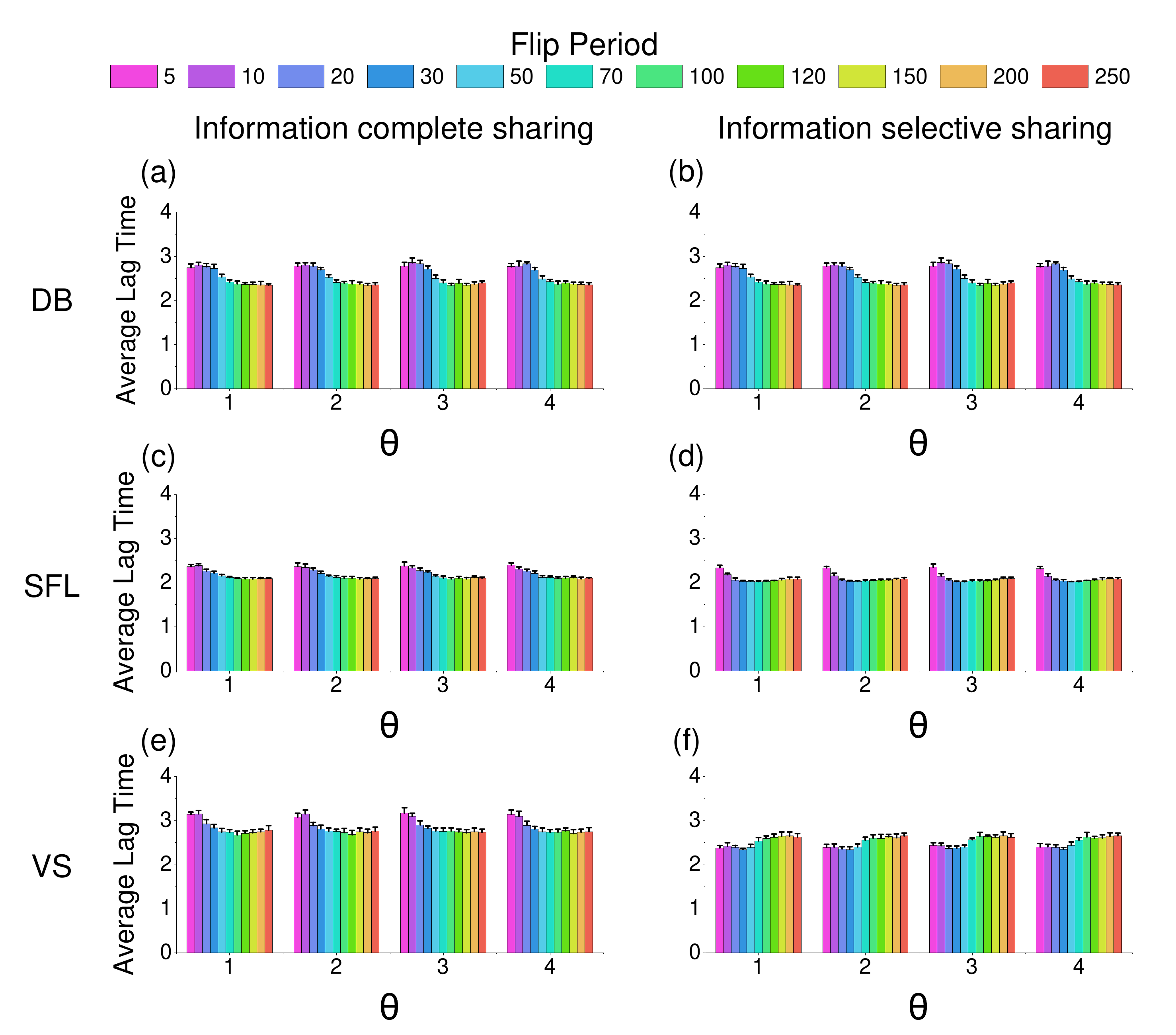}
		\caption{\textbf{Response lag of VS, DB, and SFL after environmental reversal across conformity exponents and flip periods.}
			For each condition (strategy, sharing regime, $\theta$, flip period), we run 10 independent realizations, each containing 100 environmental reversals. After each reversal, we track the proportion of decision-makers choosing the newly advantaged option. The response lag is the round at which this proportion completes its second rise, with the second rise exceeding the first; rises need not be consecutive, and the minimum lag is 2 rounds. If no such second rise occurs within one flip period, the lag is set equal to the flip period, so that reversals without a detected second rise are included in the average rather than discarded. For each realization, we average the lag over its 100 reversals; the bar height is the mean over the 10 realizations, and the error bar denotes $\pm$1 s.d. across realizations. The horizontal axis shows the conformity exponent $\theta=1$, $2$, $5$, and $10$, with colors distinguishing flip periods. Rows correspond to strategies, (a)--(b) DB, (c)--(d) SFL, (e)--(f) VS, and columns to sharing regime, (a),(c),(e) complete and (b),(d),(f) selective sharing. The average lag remains small across all conditions; VS shows the longest average lag in both sharing regimes. In complete sharing, DB is intermediate and SFL the shortest; in selective sharing, DB and SFL are both close to the minimum, with DB slightly shorter at short flip periods. Each realization runs for $100\times T_{\text{flip}}$ rounds and contains 100 environmental reversals.}
		\label{fig7:lag}
	\end{figure*}
	
	\begin{figure*}[t]
		\centering
		\includegraphics[width=1\textwidth]{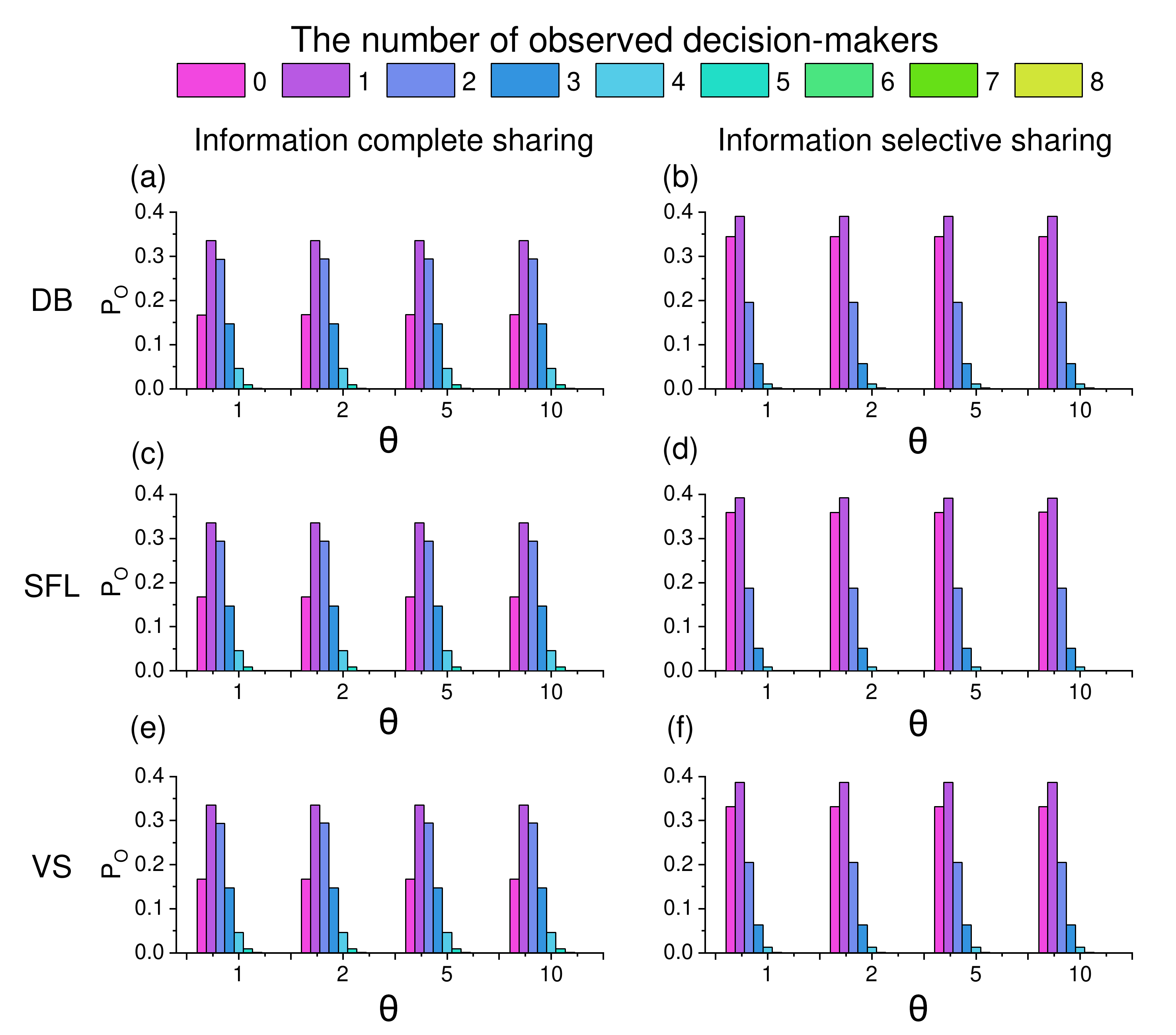}
		\caption{\textbf{Distribution of observable decision-makers per observer.} Rows correspond to strategies: (a)--(b) DB, (c)--(d) SFL, (e)--(f) VS. Columns correspond to sharing regimes: (a),(c),(e) complete sharing, (b),(d),(f) selective sharing. Each bar shows the proportion of observers $P_O$ who observe exactly 0, 1, ..., or 8 decision-makers within their Moore neighborhood, averaged over 500 rounds and 10 independent realizations. The four bars within each group correspond to $\theta=1,2,5,10$. The distributions are nearly identical across all $\theta$ values and across the three strategies. Among effective observers (those who see at least one decision-maker), about $93\%$ see only 1--3 decision-makers in complete sharing, most often 1--2, while the rest see 4--8; in selective sharing the distribution shifts leftward, with about $98\%$ seeing only 1--3 and about $89\%$--$90\%$ seeing only 1--2, most often 1. The bars for zero observable decision-makers are shown for completeness but correspond to observers who receive no social information and are excluded from the percentages quoted in the text. Thus $\theta$ has limited statistical leverage to shape demonstrator sampling.}
		\label{fig:obs_dist}
	\end{figure*}
	
	Among the three strategies, VS exhibits the longest average lag in both sharing regimes (Figs.~\ref{fig7:lag}e--~\ref{fig7:lag}f). In complete sharing, DB is intermediate and SFL the shortest; in selective sharing, DB and SFL are both close to the minimum, with DB slightly shorter at short flip periods. Before the reversal, VS has accumulated substantial inertia in favor of the old option $C_1$; after the reversal, this accumulated bias must be gradually eroded by real negative feedback. DB (Figs.~\ref{fig7:lag}a--~\ref{fig7:lag}b) and SFL (Figs.~\ref{fig7:lag}c--~\ref{fig7:lag}d) show shorter average lags. The core $Q_i$-values of DB are not directly updated by social information, enabling a clean switch driven purely by individual rewards. The relative contribution of the social feature in SFL is already small before the reversal because of feature competition, resulting in weaker social inertia. In complete sharing, SFL exhibits a slightly shorter average lag than DB: DB copies the old $Q_i$-values (strongly biased toward $C_1$) to the working copy $Q'_i$ and must still overcome this inertia to some degree; the social-frequency feature of SFL directly captures instantaneous changes in choice frequencies, allowing it to map frequency shifts to behavioral bias more rapidly. In selective sharing, DB and SFL are close to each other and to the minimum observed across all conditions; DB is slightly shorter at short flip periods, while the two become nearly indistinguishable once the flip period exceeds about 50 rounds. The longer average lag of VS under both sharing regimes confirms that the slower response of VS is a robust pattern rather than being confined to one regime.

	\begin{figure*}[t]
		\centering
		\includegraphics[width=1\textwidth]{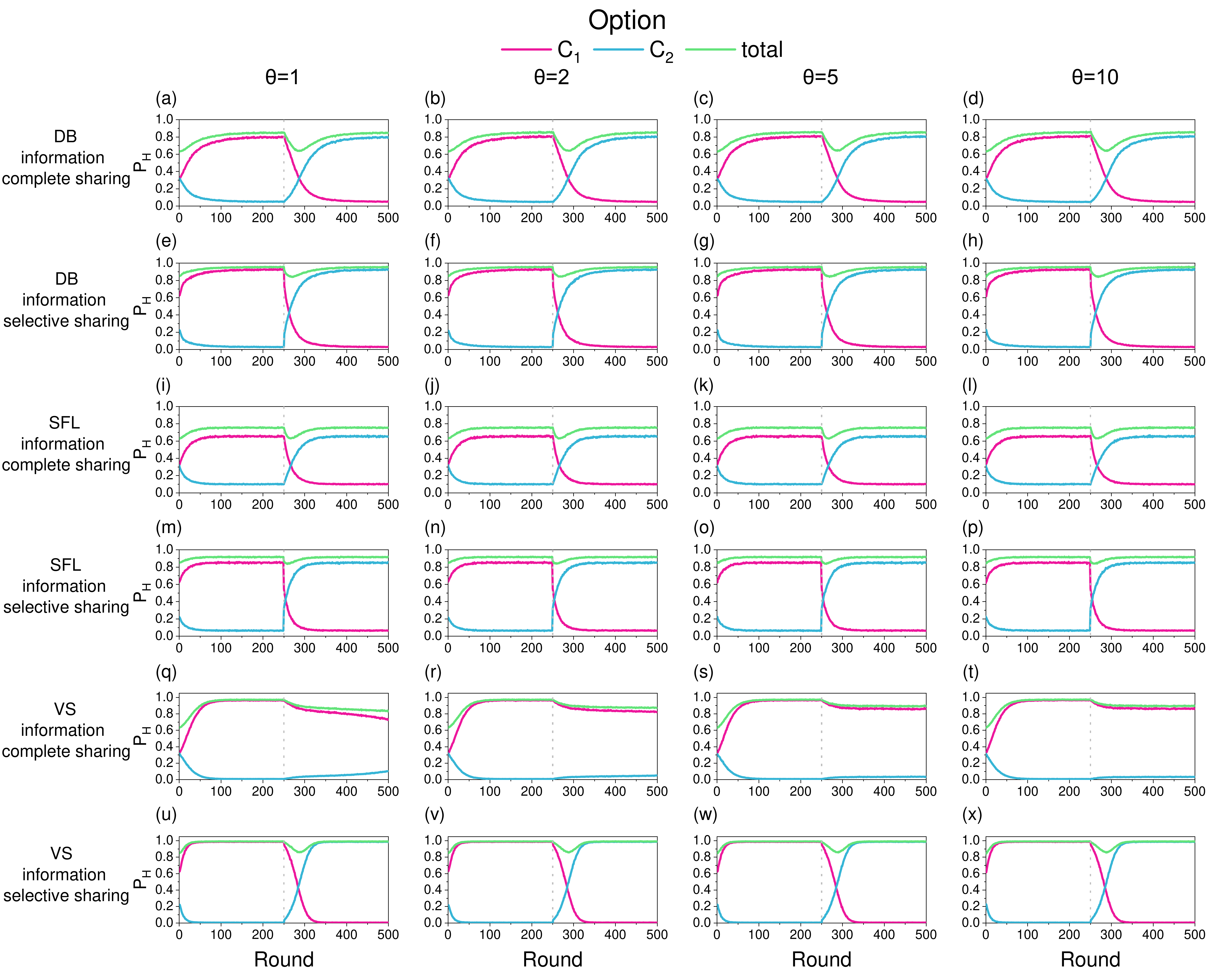}
		\caption{\textbf{Proportion of homogeneous observers among effective observers.} Subfigures (a)--(d) DB under complete sharing; (e)--(h) DB under selective sharing; (i)--(l) SFL under complete sharing; (m)--(p) SFL under selective sharing; (q)--(t) VS under complete sharing; (u)--(x) VS under selective sharing. For all strategies, the four subplots within each group correspond to $\theta=1$, $2$, $5$, and $10$. The curves are nearly identical because $\theta$ affects only demonstrator sampling, not the observed homogeneity; for SFL, any effect of $\theta$ on the choice distribution is further attenuated by feature competition. Magenta curves denote homogeneity on $C_1$, blue curves on $C_2$, and green curves denote the total homogeneous proportion. The vertical dashed line marks the environmental reversal at $T/2=250$. In steady state, total homogeneity is about $75\%$--$95\%$ under complete sharing and $90\%$--$99\%$ under selective sharing across all strategies, meaning that the vast majority of observers perceive unanimous choices among their neighboring decision-makers, so that the demonstrator-sampling rule governed by $\theta$ has little effect. Curves show averages over 10 independent realizations.}
		\label{fig:homogeneity}
	\end{figure*}
	
	\subsection{Response to Conformity Exponent}
	\label{sec:theta}
	The results above consistently show that the conformity exponent $\theta$ does not alter the qualitative behavior of any strategy under each sharing regime, regardless of its value. For SFL, the same sampling constraints apply: $\theta$ still enters demonstrator sampling, and SFL is subject to the same topological limit on local sample sizes and the same local-consensus homogenization described below. In addition, feature competition provides a further attenuation: the effect of $\theta$ is absorbed by the empirical proportion $f_i(C_k)$, and the relative contribution of the social feature to $Q_i$ declines as the identity-feature weights grow. The bottleneck for SFL is therefore feature competition (the relative weight of the social feature), not sampling bias alone. The more surprising cases are VS and DB, for which $\theta$ directly controls the strength of majority bias in demonstrator sampling, yet varying it produces no qualitative change. Why is this the case? We now examine the underlying mechanisms.
	
	Figs.~\ref{fig:obs_dist} and~\ref{fig:homogeneity} together provide the key to understanding why the conformity exponent fails to influence VS and DB. These two figures reveal that $\theta$ is effectively neutralized by two successive constraints: one on the sample size of available social information, and another on the heterogeneity of that information.
	
	Fig.~\ref{fig:obs_dist} establishes that the spatial topology fundamentally limits the number of decision-makers an observer can draw upon. The distributions are nearly identical across DB, SFL, and VS, so we describe them once for all three strategies. In complete sharing, approximately $93\%$ of effective observers have access to only one to three decision-makers, and about $76\%$ see only one or two. In selective sharing, the distribution shifts even further leftward, with about $98\%$ of effective observers able to observe only one to three decision-makers, and about $89\%$--$90\%$ seeing only one or two. The Moore neighborhood thus severely restricts the sample size over which $\theta$ can operate. When an observer has only one or two decision-maker neighbors to choose from, the distinction between $\theta=1$ and $\theta=10$ becomes effectively meaningless. A single demonstrator leaves no alternative to choose from; two demonstrators yield either a unanimous result (if they agree) or an even split (if they differ), neither of which depends on the bias strength. The conformity exponent has no opportunity to express its functional role within such tightly constrained local environments.
	
	Fig.~\ref{fig:homogeneity} complements this picture by showing that, even in the minority of cases where multiple demonstrators are available, the vast majority of observations are already homogeneous. In steady state, about $75\%$--$95\%$ of effective observers under complete sharing and $90\%$--$99\%$ under selective sharing perceive unanimous choices among their neighboring decision-makers, depending on strategy and sharing regime. When all observable neighbors make the same choice, the demonstrator-sampling rule governed by $\theta$ has no effect; the observer has no alternative to choose from. Although environmental reversals temporarily introduce local heterogeneity, the recovery is rapid, and the transient windows during which $\theta$ could matter are both brief and spatially restricted.
	
	Taken together, these two figures reveal a double filtering mechanism. The first constraint, imposed jointly by spatial topology and the disclosure rule, limits the sample size of social information: $\rho$ fixes how many decision-makers fall within an observer's Moore neighborhood, and selective sharing removes failed choices from the disclosed pool, so that $\theta$ lacks sufficient statistical leverage. The second constraint, imposed by local consensus dynamics, renders the majority of observations homogeneous, removing the decision context in which $\theta$ would be called upon. Through these two successive constraints, the conformity exponent is effectively neutralized for VS and DB, explaining why its variation from 1 to 10 produces no qualitative difference in their collective behavior. SFL is also insensitive to $\theta$. That insensitivity is already visible in Ref.~\cite{15}, where the performance of SFL was unaffected by the magnitude of majority bias and by the sharing regime; in our spatially structured populations it persists, and it has two sources acting together. The first is the same filtering described above: the local sample is small and mostly homogeneous, so there is little for a majority bias to amplify. The second is specific to SFL and operates on top of it: feature competition from the identity features progressively suppresses the relative contribution of the social feature, so that even when a heterogeneous sample does occur, the conformity-weighted social signal reaches $Q_i$ only in attenuated form.
	
	\section{Discussion}
	
	We compared value shaping (VS), decision biasing (DB), and social feature learning (SFL) on square lattices. The three strategies differ in how social information is stored and whether it remains reversible: VS writes social pseudo-rewards into the core valuation, DB confines them to a temporary working copy, and SFL adjusts a social feature weight that competes with non-social features. These differences produce distinct collective profiles. VS under complete sharing achieves the fastest pre-reversal consensus but the lowest readaptation capacity, with the old option persisting near fixation after reversal. DB shows slightly weaker pre-reversal peaks but deeper and more complete post-reversal switching. SFL tracks reversals reliably and, in complete sharing, exhibits the shortest response lag, but with a contracted peak-to-trough amplitude owing to feature competition. Selective sharing improves VS and DB by filtering out failed actions, whereas SFL is largely insensitive to the sharing regime. This reading is consistent with the broader argument that collective intelligence should be judged by the sustainability of cooperative outcomes rather than by the speed of consensus alone~\cite{41}.
	
	Collective intelligence in our model is operationalized along two dimensions: consensus efficiency, the speed of convergence on the currently optimal option, and readaptation capacity, the speed and completeness of reorientation after a reversal. Both are quantified by the pre-reversal peak, the post-reversal trough, the response lag, and the tracking amplitude under cyclic reversals. These criteria are not aligned. VS under complete sharing attains the highest pre-reversal peak but the worst post-reversal trough and the longest response lag, so rapid consensus coexists with collective rigidity; DB gives a slightly lower peak but a deeper trough and a shorter lag, and is therefore the more balanced profile; SFL has the shortest average lag under complete sharing and stays close to DB under selective sharing, although feature competition contracts its peak-to-trough amplitude. Collective intelligence is thus not captured by consensus efficiency alone, and the weighting of the two dimensions depends on the memory architecture of the strategy and on the sharing regime.
	
	A central question is the extent to which these patterns reflect spatial structure rather than parameter effects. Our well-mixed baseline is taken from Suganuma et al.~\cite{15}, with the same VS and DB update rules and with the SFL implementation reported in their SI Appendix. Some trends survive spatial structure: DB remains insensitive to $\theta$ and keeps its adaptability, and SFL stays below DB. Others change qualitatively. In Ref.~\cite{15} a larger $\theta$ made VS increasingly dependent on social information, and its post-reversal tracking collapsed as majority bias and group size grew, whereas on the lattice the same $\theta$ has no qualitative effect on any strategy, because an observer samples at most eight neighbors and most effective observers see only one to three decision-makers. The efficiency advantage of VS also hardens: under complete sharing it becomes a near-irreversible lock-in with a $\rho$ threshold and spatial fragmentation, whereas selective sharing restores reversibility at every $\rho$, so that the efficiency--flexibility trade-off can be decoupled by the disclosure rule alone. Much of the parameter dependence, by contrast, is qualitatively similar in both settings: excessively high $\alpha_{\text{obs}}$ (single-observation noise) and excessively high $\alpha_{\text{ind}}$ (overfitting to local samples) degrade performance in either case, and the lattice only modulates their severity. The spatial effects we identify are therefore those that change qualitatively, and the distinction between a transient action-level bias (DB) and a slow, cached valuation (VS) that underlies this decoupling echoes the model-based versus model-free dissociation~\cite{46}.

	Several simplifying assumptions limit the generality of our conclusions. The square lattice does not capture small-world properties or heterogeneous connectivity~\cite{6,47}; the binary single-reversal design differs from gradual environmental drift and from environments in which the payoff structure itself is uncertain~\cite{17,35,61}; the homogeneous and passive observation assumption ignores strategic ignoring of social information~\cite{8,9,45}; and the binary sharing switch oversimplifies continuous signal fidelity~\cite{48}. Future work could introduce heterogeneous networks~\cite{51}, multi-armed bandits or continuous action spaces~\cite{44,52}, adaptive gating mechanisms~\cite{53}, and more realistic signal-fidelity distributions, and conduct human experiments on structured networks~\cite{16}. It could also examine whether VS lock-in can be mitigated by rewiring links based on neighbor reliability~\cite{54,49}, whether meta-learning clarifies how individuals regulate their reliance on social information~\cite{53}, and whether the null effect of $\theta$ for VS and DB holds across a broader class of locally dense but globally sparse networks~\cite{55}. On the engineering side, DB-like mechanisms may offer a robust design for decentralized decision-making in dynamic environments~\cite{56}. Overall, the relative advantages of the three strategies are not fixed algorithmic properties but emergent outcomes of the interplay between memory architecture, information-sharing rules, and spatial topology.
	
	\begin{acknowledgments}
		Financial support from NSFC (Grants No.~62273266 and No.~62036002) is gratefully acknowledged.
	\end{acknowledgments}
	
	\section*{Data availability}
	The data that support the findings of this article are available from the corresponding authors upon reasonable request.
	
	\appendix
	\renewcommand{\thefigure}{S\arabic{figure}}
	\setcounter{figure}{0}
	\section{Supplementary Results for Observational Learning Rate}
	\label{sec:appendix_alpha_obs}
	
\begin{figure*}[htbp]
		\centering
		\includegraphics[width=1\textwidth]{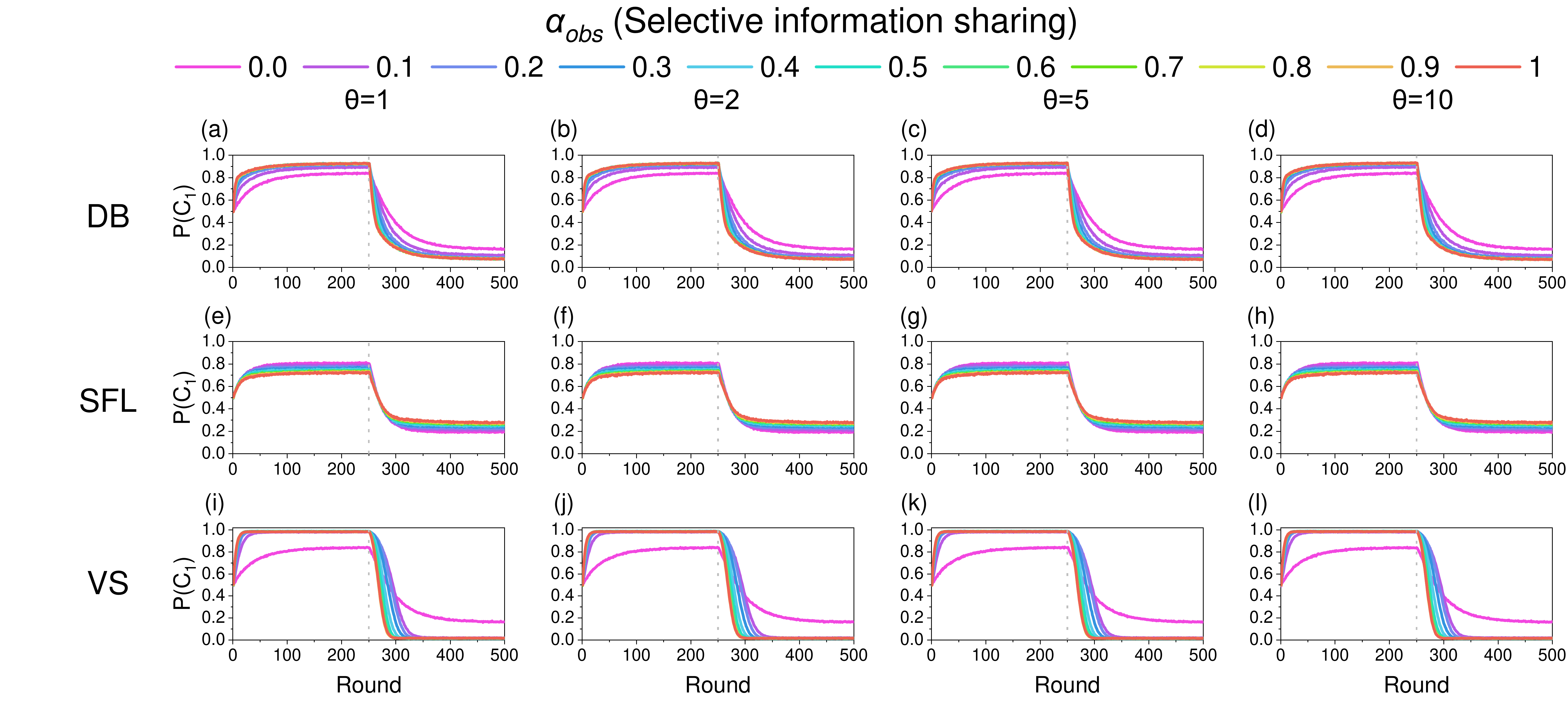}
		\caption{\textbf{Performance of DB, SFL, and VS across observational learning rate $\alpha_{\text{obs}}$ (ranging from $0.0$ to $1.0$) under selective sharing.} Each subplot shows the proportion of agents choosing $C_1$ over 500 rounds. The vertical dashed line marks the environmental reversal at $T/2$. Different colored curves represent different $\alpha_{\text{obs}}$ values. Rows correspond to strategies: (a)--(d) DB, (e)--(h) SFL, (i)--(l) VS. Columns, from left to right, correspond to $\theta=1$, $2$, $5$, and $10$. In contrast to complete sharing, all three strategies exhibit monotonic trends under selective sharing: DB and VS improve with increasing $\alpha_{\text{obs}}$, while SFL retains its monotonic decline.}
		\label{figS1:alpha_obs_S}
	\end{figure*}

\begin{figure*}[htbp]
		\centering
		\includegraphics[width=0.8\textwidth]{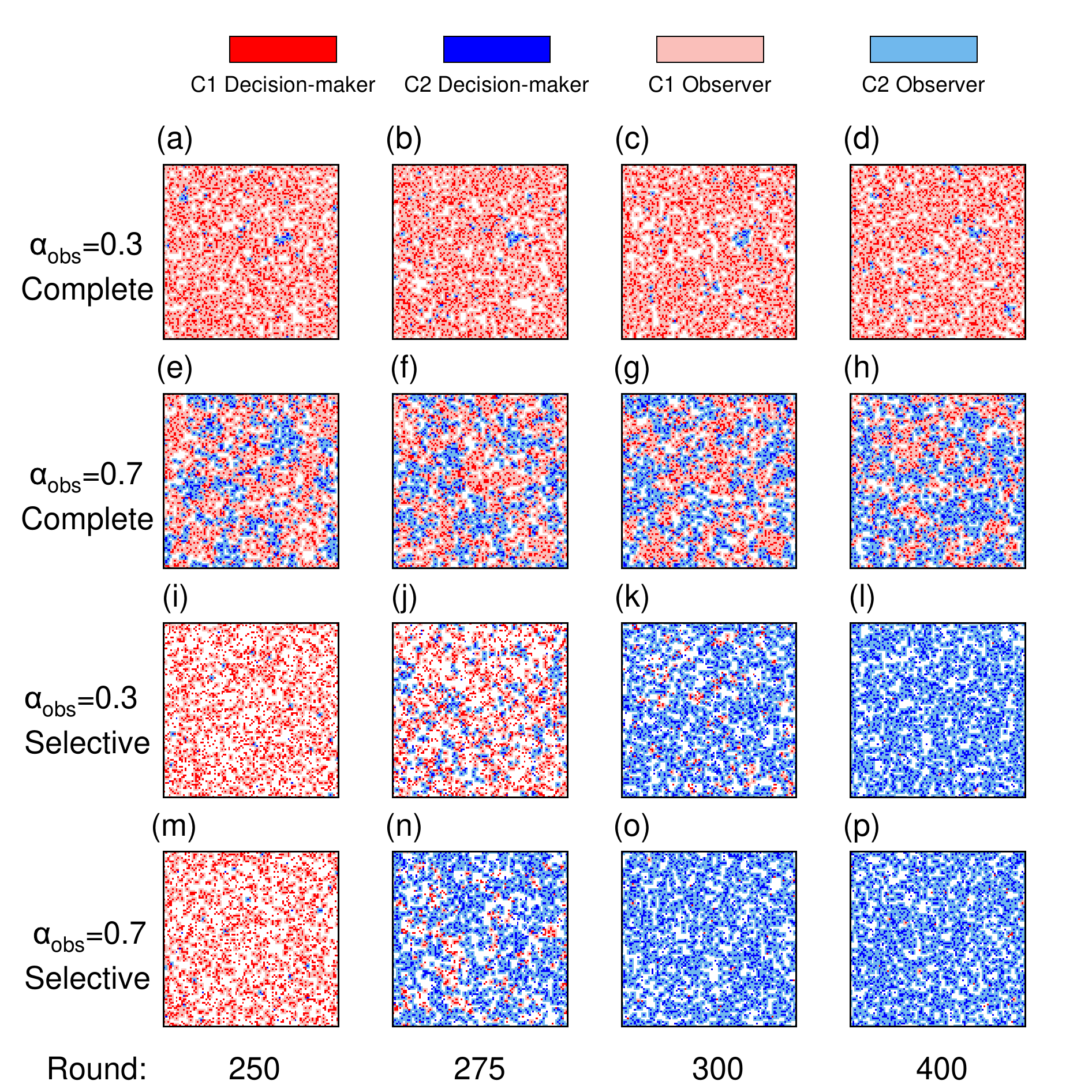}
		\caption{\textbf{Spatial snapshots of VS under complete and selective sharing.} Each panel shows the $100\times100$ lattice at rounds $250$, $275$, $300$, and $400$ (columns, with reversal at $T/2=250$); the four panels in each group correspond to these rounds in this order. Rows correspond to: (a)--(d) complete sharing, $\alpha_{\text{obs}}=0.3$; (e)--(h) complete sharing, $\alpha_{\text{obs}}=0.7$; (i)--(l) selective sharing, $\alpha_{\text{obs}}=0.3$; (m)--(p) selective sharing, $\alpha_{\text{obs}}=0.7$. Red and blue denote decision-makers who chose $C_1$ and $C_2$; light red and light blue denote observers whose demonstrator selected $C_1$ and $C_2$, respectively. Under complete sharing at moderate $\alpha_{\text{obs}}$, the lattice stays locked to $C_1$ after reversal; at high $\alpha_{\text{obs}}$, observation noise produces fragmented, disordered states. Under selective sharing, coherent wave fronts of $C_2$ propagate across the lattice, and larger $\alpha_{\text{obs}}$ accelerates propagation.}
		\label{figS2:spatial_VS}
	\end{figure*}

\begin{figure*}[htbp]
		\centering
		\includegraphics[width=0.8\textwidth]{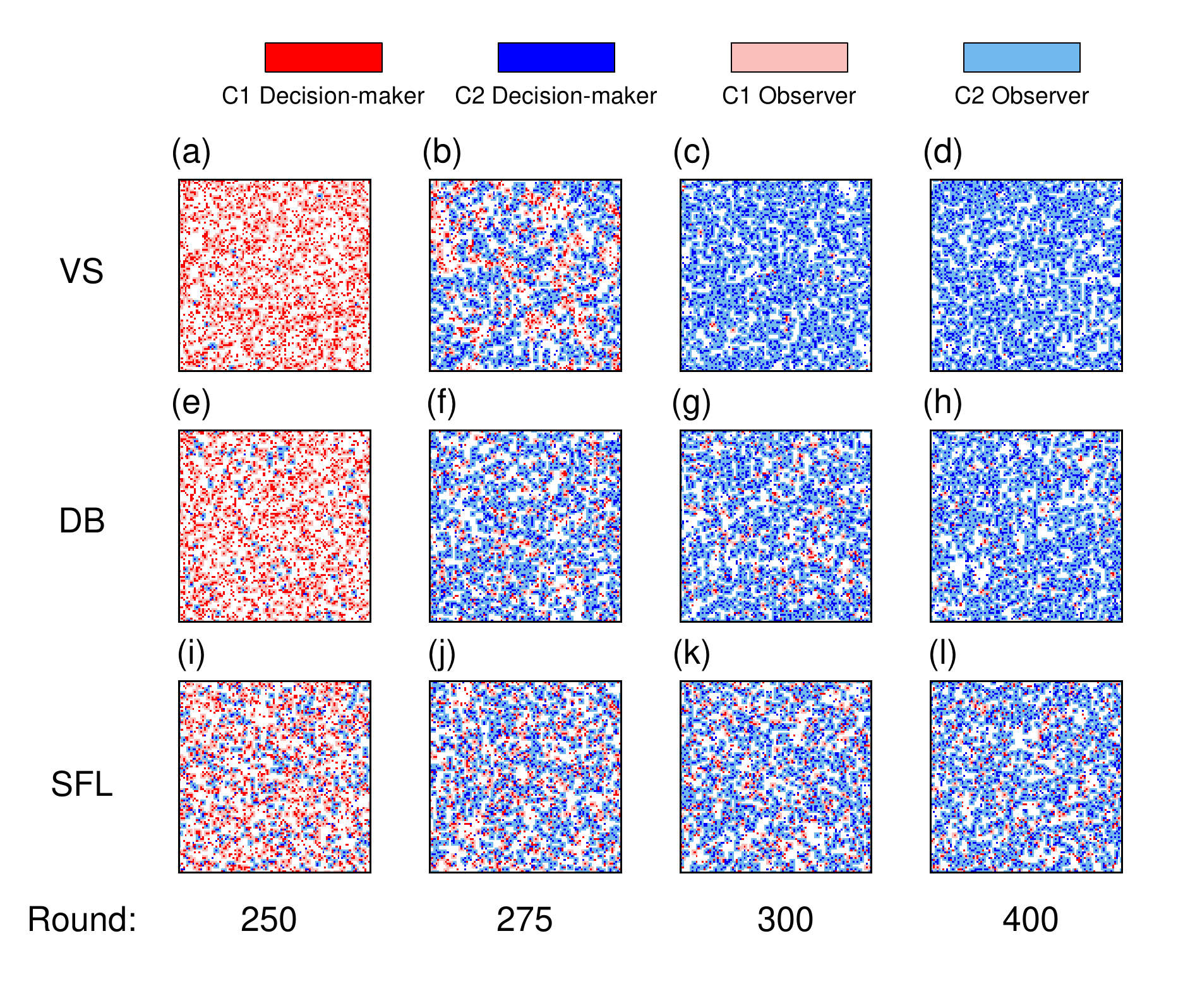}
		\caption{\textbf{Spatial propagation of correct choices after reversal for VS, DB, and SFL under selective sharing at $\alpha_{\text{obs}}=0.5$.} Each panel shows the $100\times100$ lattice at rounds $250$, $275$, $300$, and $400$ (columns, with reversal at $T/2=250$); the four panels in each group correspond to these rounds in this order. Rows correspond to strategies: (a)--(d) VS, (e)--(h) DB, (i)--(l) SFL. Red and blue denote decision-makers who chose $C_1$ and $C_2$; light red and light blue denote observers whose demonstrator selected $C_1$ and $C_2$, respectively. VS achieves the fastest and most complete takeover by the new optimal option, DB shows intermediate propagation, and SFL yields the slowest and least complete reorientation. This ordering reflects differences in how each architecture accumulates and retains social information. The value $\alpha_{\text{obs}}=0.5$ is shared by all three strategies, so that the comparison is not confounded by differing social-input strengths.}
		\label{figS3:spatial_all}
	\end{figure*}

\begin{figure*}[htbp]
		\centering
		\includegraphics[width=0.8\textwidth]{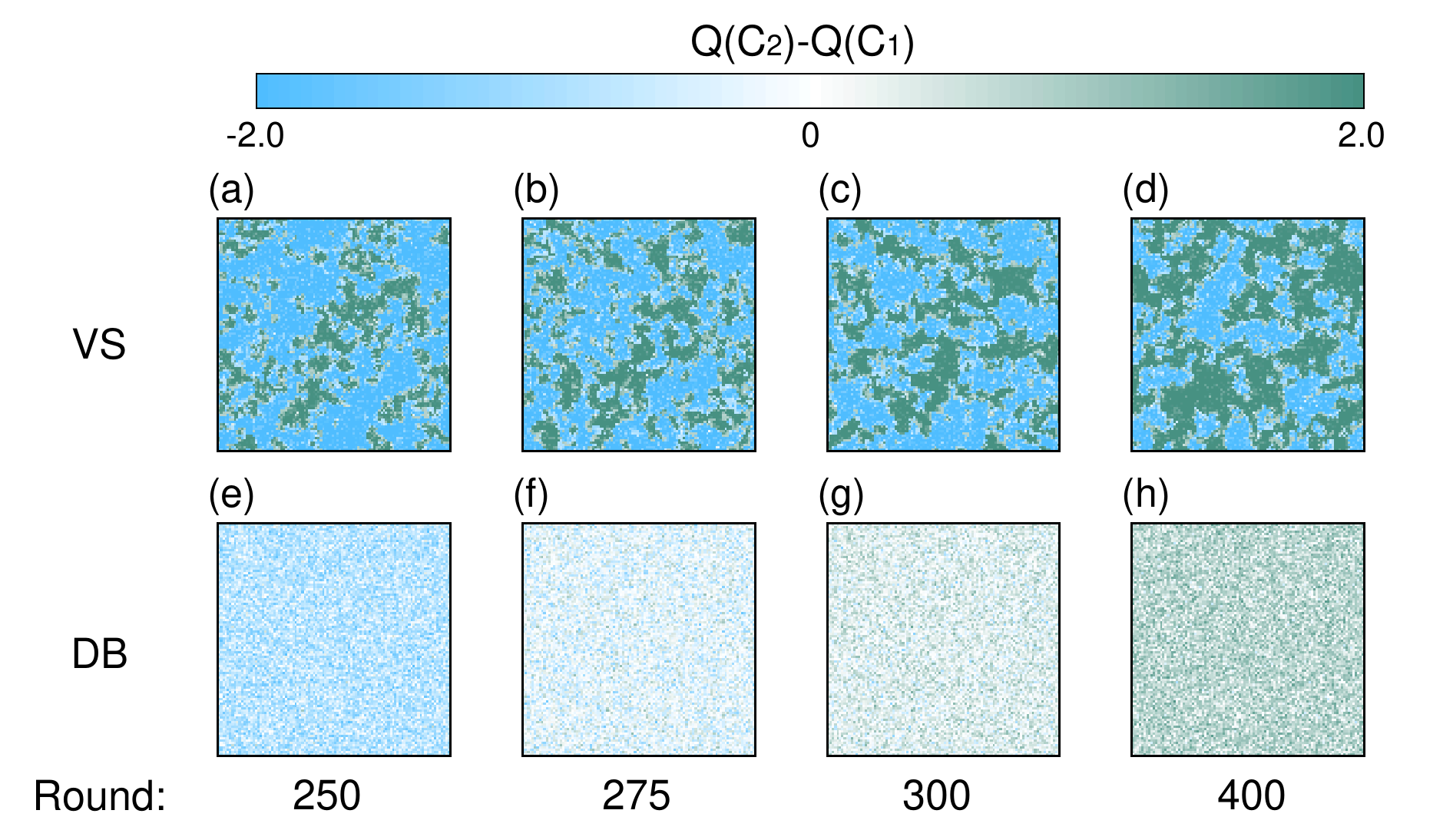}
		\caption{\textbf{Heatmaps of $Q(C_2)-Q(C_1)$ for VS and DB under complete sharing at $\alpha_{\text{obs}}=0.7$.} Rows correspond to strategies: (a)--(d) VS, (e)--(h) DB. Each panel plots the value difference $Q(C_2)-Q(C_1)$ on the $100\times100$ lattice at rounds $250$, $275$, $300$, and $400$ (columns, with reversal at $T/2=250$); the four panels in each group correspond to these rounds in this order. Blue indicates a bias toward $C_1$; green indicates a bias toward $C_2$. VS develops sharp, persistent bimodal domains, with many regions trapped in negative (blue) states long after reversal. DB exhibits smooth, spatially uniform relaxation from negative toward positive values, without stable trapped domains.}
		\label{figS4:q_diff}
	\end{figure*}

\begin{figure*}[htbp]
		\centering
		\includegraphics[width=1\textwidth]{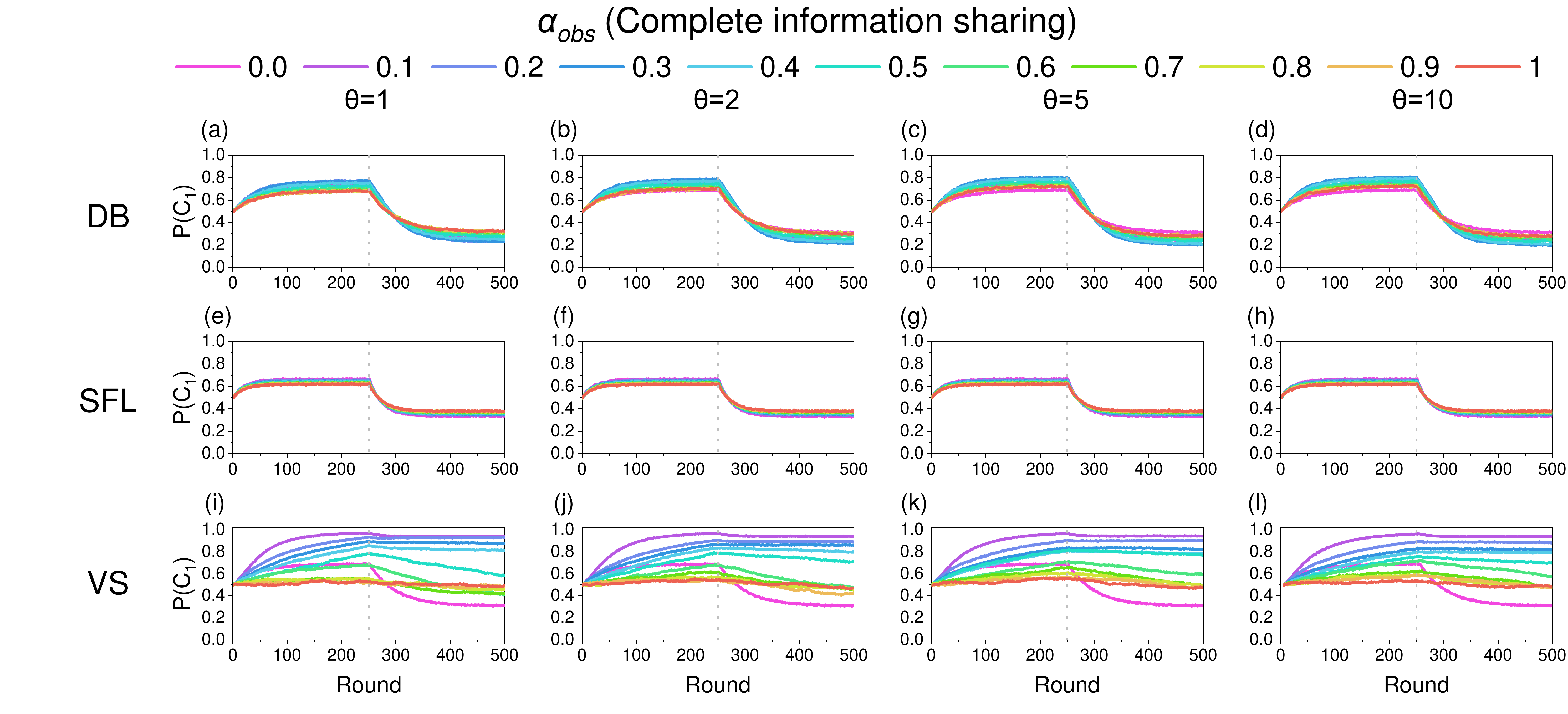}
		\caption{\textbf{Performance of DB, SFL, and VS across $\alpha_{\text{obs}}$ under complete sharing with reduced reward contrast ($p=0.6/0.4$).} Each subplot shows the proportion of agents choosing $C_1$ over 500 rounds. The vertical dashed line marks the environmental reversal at $T/2$. Curves correspond to different $\alpha_{\text{obs}}$. Rows correspond to strategies: (a)--(d) DB, (e)--(h) SFL, (i)--(l) VS. Columns, from left to right, correspond to $\theta=1$, $2$, $5$, and $10$. All qualitative trends match the high-contrast $p=0.7/0.3$ case. For DB and SFL, the range between peak and trough values is systematically compressed. VS is also affected, but its peak-to-trough range is only slightly compressed, considerably less than for DB and SFL.}
		\label{figS5:alpha_obs_C_0.6}
	\end{figure*}

\begin{figure*}[htbp]
		\centering
		\includegraphics[width=1\textwidth]{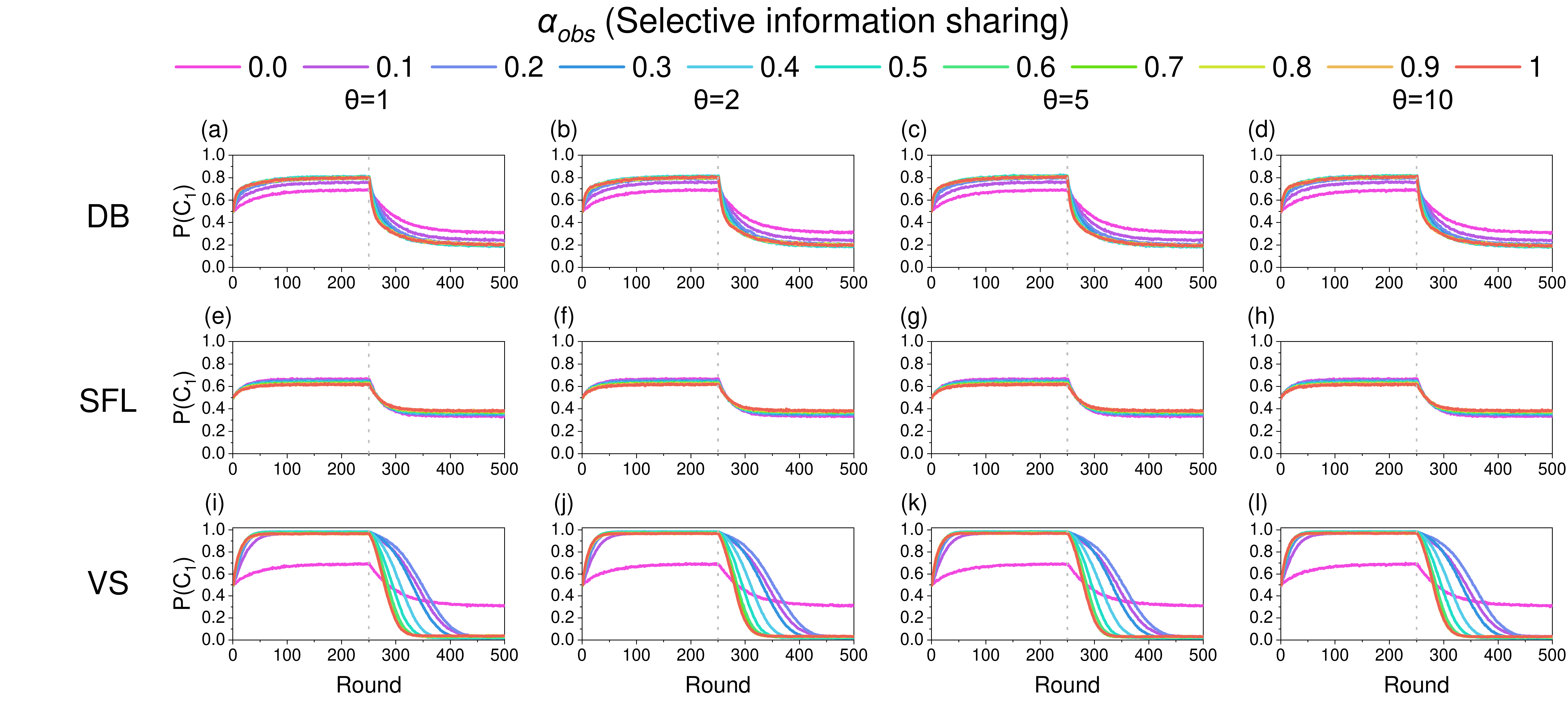}
		\caption{\textbf{Performance of DB, SFL, and VS across $\alpha_{\text{obs}}$ under selective sharing with reduced reward contrast ($p=0.6/0.4$).} Rows correspond to strategies: (a)--(d) DB, (e)--(h) SFL, (i)--(l) VS. Columns, from left to right, correspond to $\theta=1$, $2$, $5$, and $10$. Layout is otherwise identical to Fig.~\ref{figS5:alpha_obs_C_0.6}. VS and DB still improve monotonically with $\alpha_{\text{obs}}$, and SFL declines monotonically. Recovery after reversal is slower than for $p=0.7/0.3$, yet VS remains free of the lock-in observed under complete sharing and is less affected by the reduced reward contrast than DB and SFL, with only a slight compression of its extremal values.}
		\label{figS6:alpha_obs_S_0.6}
	\end{figure*}

	This appendix presents supplementary results not shown in the main text. The figures are organized as follows: performance under selective sharing (Fig.~\ref{figS1:alpha_obs_S}), spatial snapshots of VS (Fig.~\ref{figS2:spatial_VS}), spatial propagation of choices favoring the new optimum across all three strategies (Fig.~\ref{figS3:spatial_all}), mechanistic heatmaps of value differences (Fig.~\ref{figS4:q_diff}), and robustness checks with reduced reward contrast (Figs.~\ref{figS5:alpha_obs_C_0.6} and~\ref{figS6:alpha_obs_S_0.6}), followed by a per-strategy analysis of the $p=0.6/0.4$ results. Here and below, $p=0.6/0.4$ is shorthand for $p_{\text{high}}=0.6$ and $p_{\text{low}}=0.4$.
	
	Fig.~\ref{figS1:alpha_obs_S} presents the performance of the three strategies under selective sharing. Because only positively rewarded choices are disclosed, failed choices no longer enter the pool of observable demonstrators. This removes the systematic reinforcement of failed choices that arises under complete sharing (Fig.~\ref{fig2:alpha_obs_C}), so that $\alpha_{\text{obs}}$ enhances a clean social signal instead of amplifying observational noise. Fig.~\ref{figS1:alpha_obs_S} confirms the main-text observation that selective sharing eliminates VS lock-in in the default regime and converts DB's inverted-U response into monotonic improvement, while SFL remains qualitatively unchanged.
	
	Fig.~\ref{figS2:spatial_VS} visualizes the spatial dynamics underlying the behavioral regimes of VS. In complete sharing at $\alpha_{\text{obs}}=0.3$ (Figs.~\ref{figS2:spatial_VS}a--~\ref{figS2:spatial_VS}d), the lattice remains locked to the old option $C_1$ throughout the post-reversal snapshots: the four panels are essentially unchanged and no coherent $C_2$ front emerges. At $\alpha_{\text{obs}}=0.7$ (Figs.~\ref{figS2:spatial_VS}e--~\ref{figS2:spatial_VS}h), observation-driven noise generates fragmented patterns that prevent global consensus. In selective sharing (Figs.~\ref{figS2:spatial_VS}i--~\ref{figS2:spatial_VS}l), VS develops coherent wave-like reorientation toward $C_2$, and larger $\alpha_{\text{obs}}$ speeds up the propagation front (Figs.~\ref{figS2:spatial_VS}m--~\ref{figS2:spatial_VS}p vs. Figs.~\ref{figS2:spatial_VS}i--~\ref{figS2:spatial_VS}l). These snapshots support the mechanistic interpretation in the main text: complete sharing produces entrenched valuation biases that trap the population, whereas selective sharing supports spatially coherent adaptive reorientation.
	
	Fig.~\ref{figS3:spatial_all} highlights how distinct memory architectures of VS, DB, and SFL shape the completeness of adaptive switching. All three strategies are shown at a common $\alpha_{\text{obs}}=0.5$, the midpoint of the scanned range, at which social input already dominates individual updating, so that the comparison isolates how each architecture stores and retains social information rather than how strongly social input is weighted. VS permanently embeds observed actions into its core $Q_i$ values via pseudo-reward updates, enabling fast accumulation of consistent social information. DB, although benefiting from clean social signals under selective sharing, confines social influence to a working copy $Q'_i$ that resets after each decision round, slowing signal propagation. SFL is subject to the same structural bottleneck described in the main text: the relative contribution of its social feature is progressively suppressed by feature competition as the identity-feature weights grow, diminishing even the impact of reliable social signals. As a result, SFL exhibits the slowest and least complete spatial reorientation, consistent with the lower peaks and shallower post-reversal recovery it shows relative to DB in the main text.
	
	The internal valuation dynamics responsible for these differences are illustrated by heatmaps of the $Q$-value difference in Fig.~\ref{figS4:q_diff}. Fig.~\ref{figS4:q_diff} reveals the mechanism behind the fragmented, persistent valuation bias that VS retains under complete sharing. We use $\alpha_{\text{obs}}=0.7$ here so that VS and DB are compared at the same parameter value, at which observation noise has already weakened the lock-in of VS but its pseudo-reward-driven bias persists in the spatial pattern. For VS, maps of $Q(C_2)-Q(C_1)$ show a pronounced bimodal structure: local regions are either strongly negative (blue) or strongly positive (green), separated by sharp cluster boundaries. At round $250$ (immediately after reversal), most of the lattice carries negative values, encoding a strong preference for the previously optimal $C_1$, and these values are already close to their saturation limits. In later rounds ($275$, $300$, $400$), green clusters gradually expand, yet the overall distribution remains bimodal, with many regions remaining in the blue state. This clustering originates from VS's permanent pseudo-reward updates under complete sharing, which amplify local observational noise: both positively rewarded and failed choices of the old option reinforce the local consensus, forming self-stabilizing positive-feedback domains. Consequently, regions initially favoring $C_1$ become trapped at large negative $Q$-differences, while regions that early sample $C_2$ drift toward positive values, and global convergence to the new optimum remains incomplete. By contrast, DB (Figs.~\ref{figS4:q_diff}e--~\ref{figS4:q_diff}h) exhibits spatially uniform, gradual transitions from negative to positive $Q$-differences, because its working-copy scheme prevents long-term value entrenchment and permits smooth reorientation. These heatmaps confirm the main-text mechanism: permanent memory in VS creates rigid, history-dependent valuation biases resistant to change, while DB's transient social buffer preserves adaptability.
	
	Figs.~\ref{figS5:alpha_obs_C_0.6} and~\ref{figS6:alpha_obs_S_0.6} show the performance of the three strategies when the reward probability contrast is reduced from $0.7/0.3$ to $0.6/0.4$. The weaker reward contrast reduces the reward gap between the two options from $0.4$ to $0.2$. The effects differ across strategies owing to their architectural differences.
	
	Under complete sharing (Fig.~\ref{figS5:alpha_obs_C_0.6}), the qualitative response patterns are preserved. For DB and SFL, the extremal values are compressed systematically relative to the $0.7/0.3$ case: DB retains its inverted-U profile with the optimum still near $\alpha_{\text{obs}}=0.2$--$0.3$, but its pre-reversal peak is lower and its post-reversal residual is higher, and SFL remains monotonically decreasing with compressed extremes. This compression arises because DB's $Q_i$ updates rely entirely on real individual rewards, so a smaller reward contrast weakens the corrective force of positive and negative feedback on the core $Q$-values, and because the identity-feature weights of SFL converge to a smaller effective $Q$-difference. By contrast, VS is less affected than DB and SFL, although its extremal values are also somewhat compressed: its non-monotonic response persists, a peak in lock-in remains near $\alpha_{\text{obs}}=0.3$, and the residual fraction, while lower than the $0.95$ value observed at $p=0.7/0.3$, retains the same qualitative shape and location. After reversal, the old option still has a $40\%$ chance of success, so the failures it produces continue to reinforce $C_1$, but the overall impact on VS is milder than on DB and SFL, with only a slight compression of its peak-to-trough range.
	
	Under selective sharing (Fig.~\ref{figS6:alpha_obs_S_0.6}), VS and DB still show monotonically improving curves as $\alpha_{\text{obs}}$ grows, but post-reversal recovery becomes systematically slower than in the $0.7/0.3$ case. Two factors contribute. First, the new optimal option yields reward only $60\%$ of the time, so the supply of transmissible positively rewarded observations becomes sparser. Second, the old option is positively rewarded in $40\%$ of trials, increasing the chance that agents sample $C_1$ by chance before receiving corrective social information. Together, these factors delay switching. Importantly, VS does not develop the lock-in seen under complete sharing, and its qualitative behavior is less affected by the reduced reward contrast than that of DB and SFL, although its extremal values are also slightly compressed; this shows that the protection conferred by selective sharing persists even at low reward contrast. SFL behaves nearly identically across sharing regimes, and its monotonic decline is qualitatively unchanged relative to the $0.7/0.3$ condition, consistent with the conclusion that its performance limit comes from structural decay of the social feature's relative contribution rather than signal quality.
	
	\clearpage
	
	\section{Supplementary Results for Self-Learning Rate}
	\label{sec:appendix_alpha_ind}
	
\begin{figure*}[htbp]
		\centering
		\includegraphics[width=1\textwidth]{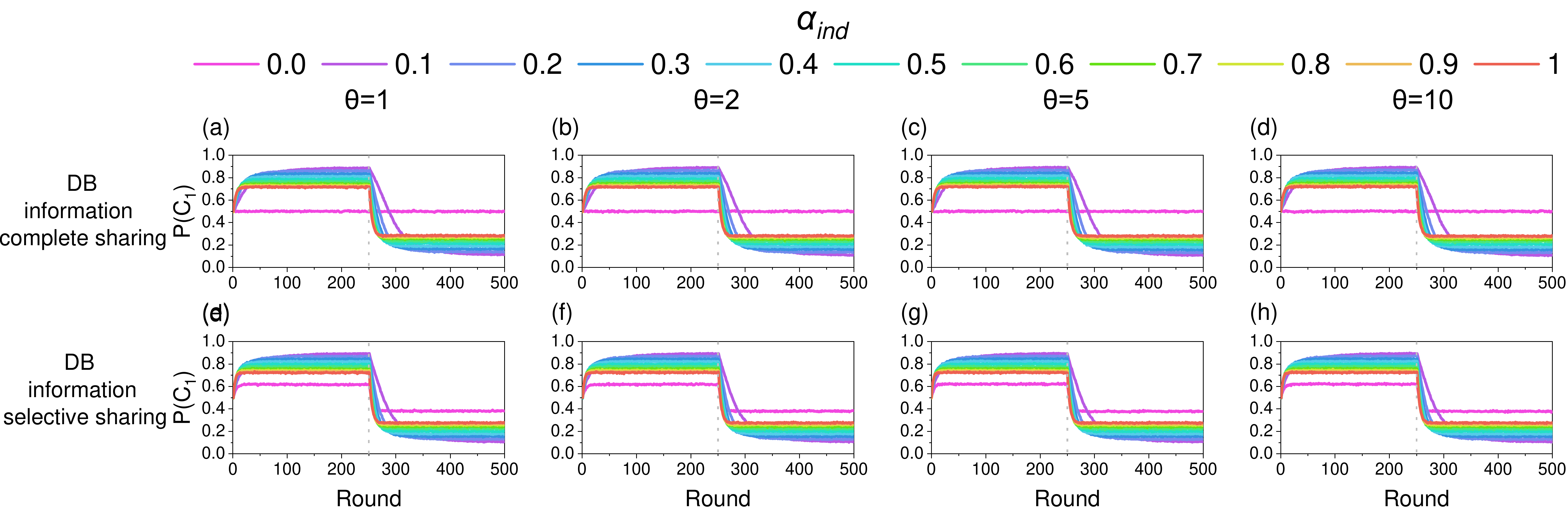}
		\caption{\textbf{Performance of DB across self-learning rate $\alpha_{\text{ind}}$ (ranging from $0.0$ to $1.0$) under complete and selective sharing.} Each subplot shows the proportion of agents choosing $C_1$ over 500 rounds. The vertical dashed line marks the environmental reversal at $T/2$. Different colored curves represent different $\alpha_{\text{ind}}$ values. Rows correspond to a sharing regime: (a)--(d) complete sharing, (e)--(h) selective sharing. Columns, from left to right, correspond to $\theta=1$, $2$, $5$, and $10$. DB exhibits monotonic degradation with increasing $\alpha_{\text{ind}}$ for $\alpha_{\text{ind}}\ge0.1$: higher $\alpha_{\text{ind}}$ yields lower pre-reversal peaks and shallower post-reversal recovery.}
		\label{figS7:DB_alpha_ind}
	\end{figure*}

\begin{figure*}[htbp]
		\centering
		\includegraphics[width=1\textwidth]{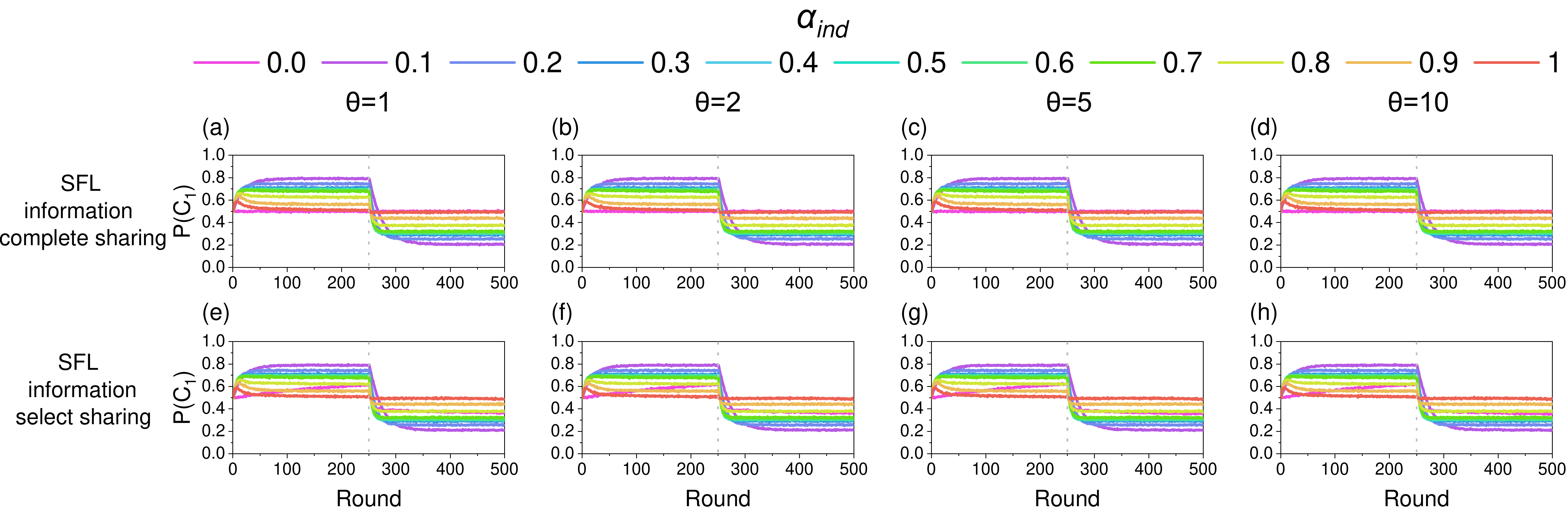}
		\caption{\textbf{Performance of SFL across self-learning rate $\alpha_{\text{ind}}$ (ranging from $0.0$ to $1.0$) under complete and selective sharing.} Each subplot shows the proportion of agents choosing $C_1$ over 500 rounds. The vertical dashed line marks the environmental reversal at $T/2$. Different colored curves represent different $\alpha_{\text{ind}}$ values. Rows correspond to a sharing regime: (a)--(d) complete sharing, (e)--(h) selective sharing. Columns, from left to right, correspond to $\theta=1$, $2$, $5$, and $10$. For $\alpha_{\text{ind}}\ge0.1$, SFL shows the same qualitative degradation trend as DB, but with peaks systematically lower and post-reversal recovery systematically shallower, reflecting the feature competition mechanism. At $\alpha_{\text{ind}}=0$, SFL and DB differ because SFL accumulates social statistics across observation rounds within each decision cycle and retains a persistent social weight $w_{i,\text{social}}$ across decision rounds.}
		\label{figS8:SFL_alpha_ind}
	\end{figure*}

\begin{figure*}[htbp]
		\centering
		\includegraphics[width=0.8\textwidth]{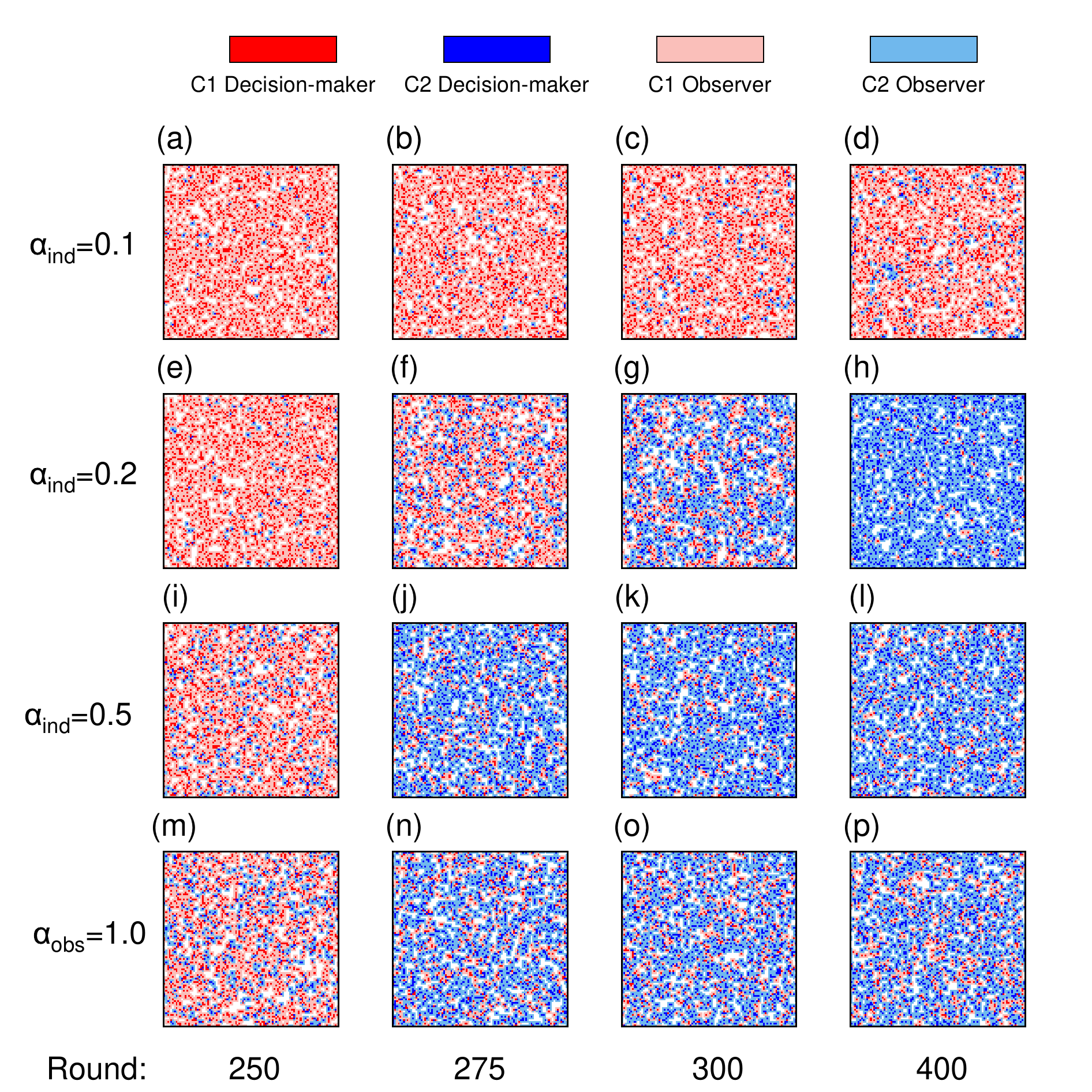}
		\caption{\textbf{Spatial snapshots of VS under complete sharing at different self-learning rates $\alpha_{\text{ind}}$.} Each panel shows the $100\times100$ lattice at rounds $250$, $275$, $300$, and $400$ (columns, with reversal at $T/2=250$); the four panels in each group correspond to these rounds in this order. Rows correspond to: (a)--(d) $\alpha_{\text{ind}}=0.1$; (e)--(h) $\alpha_{\text{ind}}=0.2$; (i)--(l) $\alpha_{\text{ind}}=0.5$; (m)--(p) $\alpha_{\text{ind}}=0.7$. Red and blue denote decision-makers who chose $C_1$ and $C_2$; light red and light blue denote observers whose demonstrator selected $C_1$ and $C_2$, respectively. At $\alpha_{\text{ind}}=0.1$ the lattice stays locked to $C_1$ and no reorientation occurs. Among the settings that do reorient, higher $\alpha_{\text{ind}}$ accelerates reorientation but leaves a shallower post-reversal recovery, reflecting the trade-off between directional response and overfitting to local sampling noise.}
		\label{figS9:VS_alpha_ind_spatial}
	\end{figure*}

\begin{figure*}[htbp]
		\centering
		\includegraphics[width=1\textwidth]{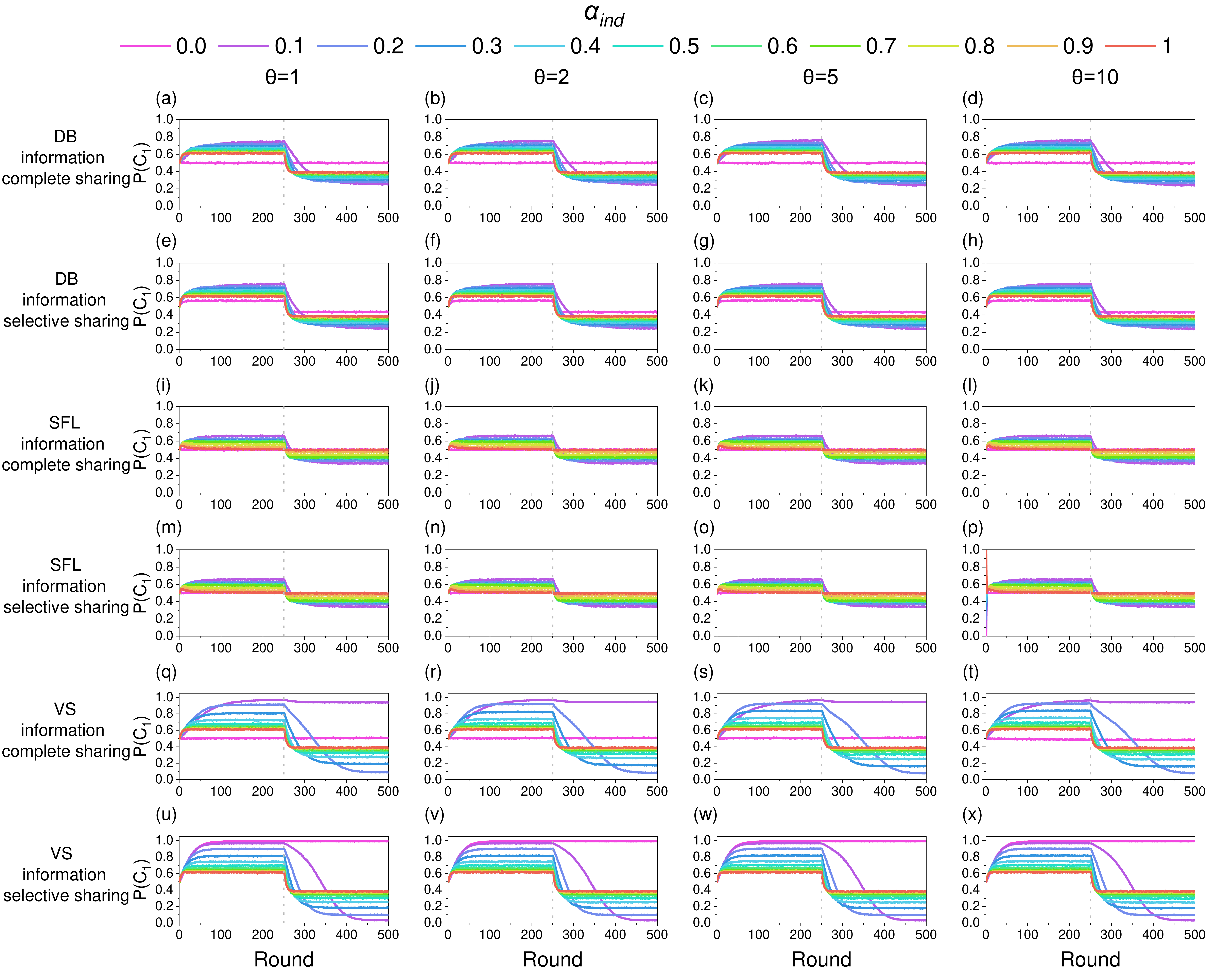}
		\caption{\textbf{Performance of DB, SFL, and VS across self-learning rate $\alpha_{\text{ind}}$ (ranging from $0.0$ to $1.0$) with reduced reward contrast ($p_{\text{high}}=0.6$, $p_{\text{low}}=0.4$).} Panels are grouped by strategy and sharing regime: (a)--(d) DB under complete sharing, (e)--(h) DB under selective sharing, (i)--(l) SFL under complete sharing, (m)--(p) SFL under selective sharing, (q)--(t) VS under complete sharing, (u)--(x) VS under selective sharing. Within each group, the four panels correspond to $\theta=1$, $2$, $5$, and $10$. Different colored curves represent different $\alpha_{\text{ind}}$ values. The qualitative patterns remain unchanged from the $0.7/0.3$ case. For DB and SFL, the extreme value ranges are systematically compressed relative to the $0.7/0.3$ case. VS is also affected, but its extreme value range is only slightly compressed, considerably less than for DB and SFL.}
		\label{figS10:alpha_ind_0.6}
	\end{figure*}

	This appendix presents supplementary results for the self-learning rate $\alpha_{\text{ind}}$. The figures are organized as follows: DB performance (Fig.~\ref{figS7:DB_alpha_ind}), SFL performance (Fig.~\ref{figS8:SFL_alpha_ind}), spatial snapshots of VS across $\alpha_{\text{ind}}$ regimes (Fig.~\ref{figS9:VS_alpha_ind_spatial}), and robustness checks under reduced reward contrast (Fig.~\ref{figS10:alpha_ind_0.6}).
	
	Fig.~\ref{figS7:DB_alpha_ind} shows the response of DB to varying $\alpha_{\text{ind}}$ in both sharing regimes. In complete sharing (Figs.~\ref{figS7:DB_alpha_ind}a--~\ref{figS7:DB_alpha_ind}d), $\alpha_{\text{ind}}=0$ yields weak random fluctuations around $0.5$, as the core $Q_i$-values remain unchanged and only the round-reset working copy $Q'_i$ drives choice. For $\alpha_{\text{ind}}\ge 0.1$, a consistent pattern emerges across all $\theta$ values: higher $\alpha_{\text{ind}}$ leads to lower pre-reversal peaks and shallower post-reversal recovery. This is because the $Q_i$-values of DB are updated solely by individual experience; high $\alpha_{\text{ind}}$ makes agents overfit to their local reward samples, suppressing the globally correct social signal. In selective sharing (Figs.~\ref{figS7:DB_alpha_ind}e--~\ref{figS7:DB_alpha_ind}h), $\alpha_{\text{ind}}=0$ enables limited instantaneous tracking---$Q'_i$ rises before reversal and declines afterward---but this remains the weakest case among the selective-sharing settings. For $\alpha_{\text{ind}}\ge 0.1$, the same degradation pattern holds in selective sharing: higher $\alpha_{\text{ind}}$ yields lower peaks and shallower post-reversal recovery.
	
	For $\alpha_{\text{ind}}\ge 0.1$, SFL exhibits qualitatively the same trends as DB. At $\alpha_{\text{ind}}=0$, the two strategies differ because SFL accumulates social statistics across observation rounds within each decision cycle, and only the persistent social weight $w_{i,\text{social}}$ survives across decision rounds, whereas DB's working copy is reset after each decision round (Fig.~\ref{figS8:SFL_alpha_ind}). In complete sharing (Figs.~\ref{figS8:SFL_alpha_ind}a--~\ref{figS8:SFL_alpha_ind}d), $\alpha_{\text{ind}}=0$ yields choices driven by social frequency. The identity-feature weights $w_{i,1}$ and $w_{i,2}$ are frozen, while $w_{i,\text{social}}$ may still adapt if $\alpha_{\text{obs}}>0$. For $\alpha_{\text{ind}}\ge 0.1$, higher $\alpha_{\text{ind}}$ again leads to lower peaks and shallower post-reversal recovery. In selective sharing (Figs.~\ref{figS8:SFL_alpha_ind}e--~\ref{figS8:SFL_alpha_ind}h), the same monotonic degradation with increasing $\alpha_{\text{ind}}$ is observed. However, the peaks of SFL are systematically lower and its post-reversal recovery systematically shallower than those of DB across all parameter combinations, confirming the performance gap discussed in the main text. This quantitative gap stems from the feature competition mechanism: as non-social feature weights grow with self-learning, the relative contribution of the social-frequency feature to $Q_i$ is progressively suppressed, resulting in less stable and persistent amplification of social information compared to the transient working-copy bias of DB.
	
	Fig.~\ref{figS9:VS_alpha_ind_spatial} visualizes the spatial dynamics of VS under complete sharing across different $\alpha_{\text{ind}}$ values. At $\alpha_{\text{ind}}=0.1$ (Figs.~\ref{figS9:VS_alpha_ind_spatial}a--~\ref{figS9:VS_alpha_ind_spatial}d), the lattice remains locked to $C_1$ throughout the post-reversal snapshots: the four panels are essentially unchanged and no coherent $C_2$ front emerges---reflecting the lock-in state where weak individual updates cannot overcome the persistent influx of pseudo-rewards for $C_1$. At $\alpha_{\text{ind}}=0.2$ (Figs.~\ref{figS9:VS_alpha_ind_spatial}e--~\ref{figS9:VS_alpha_ind_spatial}h), the population begins to reorient toward $C_2$: blue regions gradually emerge and expand, indicating that individual corrections are now strong enough to partially overcome social inertia. The proportion of $C_1$ nevertheless remains high at round $300$; by round $400$, however, this setting has attained the most thorough recovery of the four, so the limitation here is speed rather than depth. At $\alpha_{\text{ind}}=0.5$ (Figs.~\ref{figS9:VS_alpha_ind_spatial}i--~\ref{figS9:VS_alpha_ind_spatial}l), the reorientation becomes markedly faster, with $C_2$ signals expanding progressively across the lattice and most of it converted by round 400, although the eventual recovery is shallower than at $\alpha_{\text{ind}}=0.2$. At $\alpha_{\text{ind}}=0.7$ (Figs.~\ref{figS9:VS_alpha_ind_spatial}m--~\ref{figS9:VS_alpha_ind_spatial}p), the switching is even faster---the wave front advances more rapidly---yet the final consensus is less complete than at $\alpha_{\text{ind}}=0.5$, reflecting the trade-off discussed in the main text: higher $\alpha_{\text{ind}}$ accelerates directional response but exacerbates overfitting to local sampling noise, resulting in lower peaks and shallower post-reversal recovery. These snapshots collectively illustrate the progression from no effective correction ($\alpha_{\text{ind}}=0.1$), to a slow but eventually thorough correction ($\alpha_{\text{ind}}=0.2$), to faster but shallower correction ($\alpha_{\text{ind}}=0.5$ and $0.7$), confirming the mechanism analysis in the main text.
	
	Finally, we examine the robustness of these findings when the reward probability gap is reduced. Fig.~\ref{figS10:alpha_ind_0.6} presents the performance curves under $p_{\text{high}}=0.6$ and $p_{\text{low}}=0.4$. For DB (Figs.~\ref{figS10:alpha_ind_0.6}a--~\ref{figS10:alpha_ind_0.6}h), the qualitative patterns observed in the $0.7/0.3$ case (Fig.~\ref{figS7:DB_alpha_ind}) remain unchanged: $\alpha_{\text{ind}}=0$ yields weak random fluctuations under complete sharing and limited instantaneous tracking under selective sharing; for $\alpha_{\text{ind}}\ge 0.1$, higher $\alpha_{\text{ind}}$ leads to lower pre-reversal peaks and shallower post-reversal recovery. The extreme value ranges are systematically compressed relative to the $0.7/0.3$ case---peaks are lower and post-reversal recovery is shallower. SFL (Figs.~\ref{figS10:alpha_ind_0.6}i--~\ref{figS10:alpha_ind_0.6}p) exhibits the same qualitative trends as DB, with peaks systematically lower and post-reversal recovery systematically shallower, and its extreme value ranges are likewise compressed, consistent with the feature competition mechanism discussed in the main text. By contrast, VS (Figs.~\ref{figS10:alpha_ind_0.6}q--~\ref{figS10:alpha_ind_0.6}x) is less affected by the reduced reward contrast than DB and SFL, although its extremal values are also somewhat compressed: the three regimes described in the main text persist under complete sharing, and the selective-sharing panels show the same qualitative behavior as in the $0.7/0.3$ case, with only slight changes in the extremal values.
	
	\clearpage
	\section{Supplementary Results for Inverse Temperature}
	\label{sec:appendix_beta}
	
\begin{figure*}[htbp]
		\centering
		\includegraphics[width=1\textwidth]{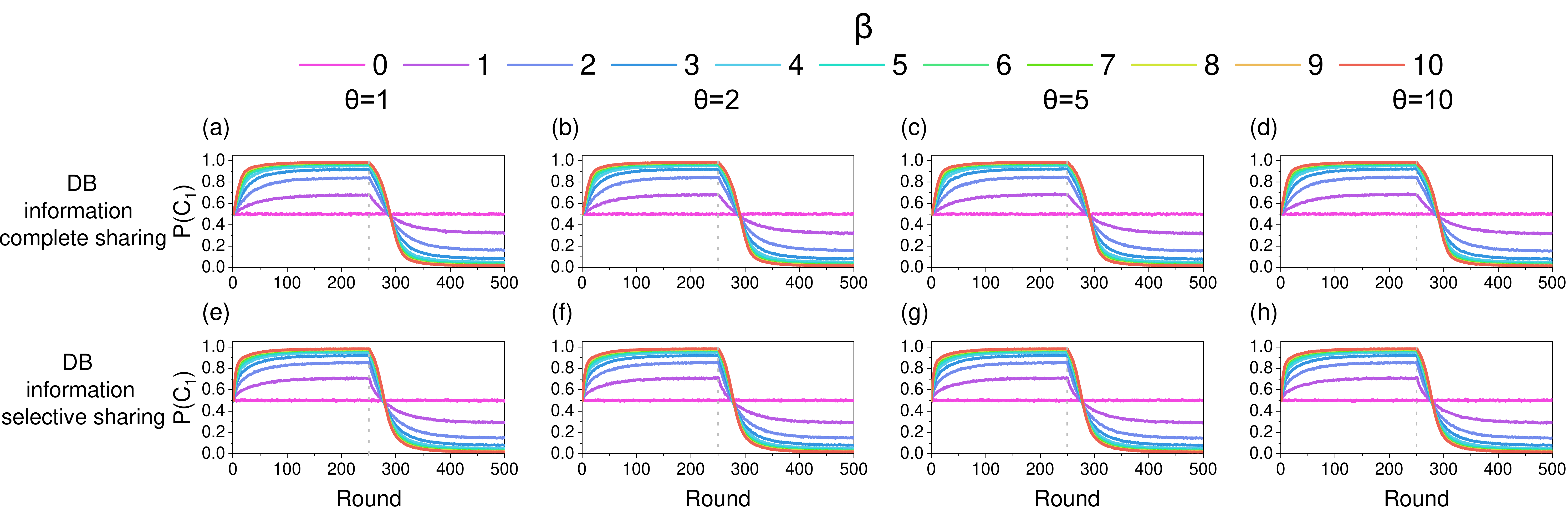}
		\caption{\textbf{Performance of DB across inverse temperature $\beta$ (ranging from $0$ to $10$) under complete and selective sharing.} Each subplot shows the proportion of agents choosing $C_1$ over 500 rounds. The vertical dashed line marks the environmental reversal at $T/2$. Different colored curves represent different $\beta$ values. Rows correspond to a sharing regime: (a)--(d) complete sharing, (e)--(h) selective sharing. Columns, from left to right, correspond to $\theta=1$, $2$, $5$, and $10$. DB improves consistently with increased $\beta$ in both regimes: higher $\beta$ yields deeper and more complete switching without lock-in.}
		\label{figS11:beta_DB}
	\end{figure*}

\begin{figure*}[htbp]
		\centering
		\includegraphics[width=1\textwidth]{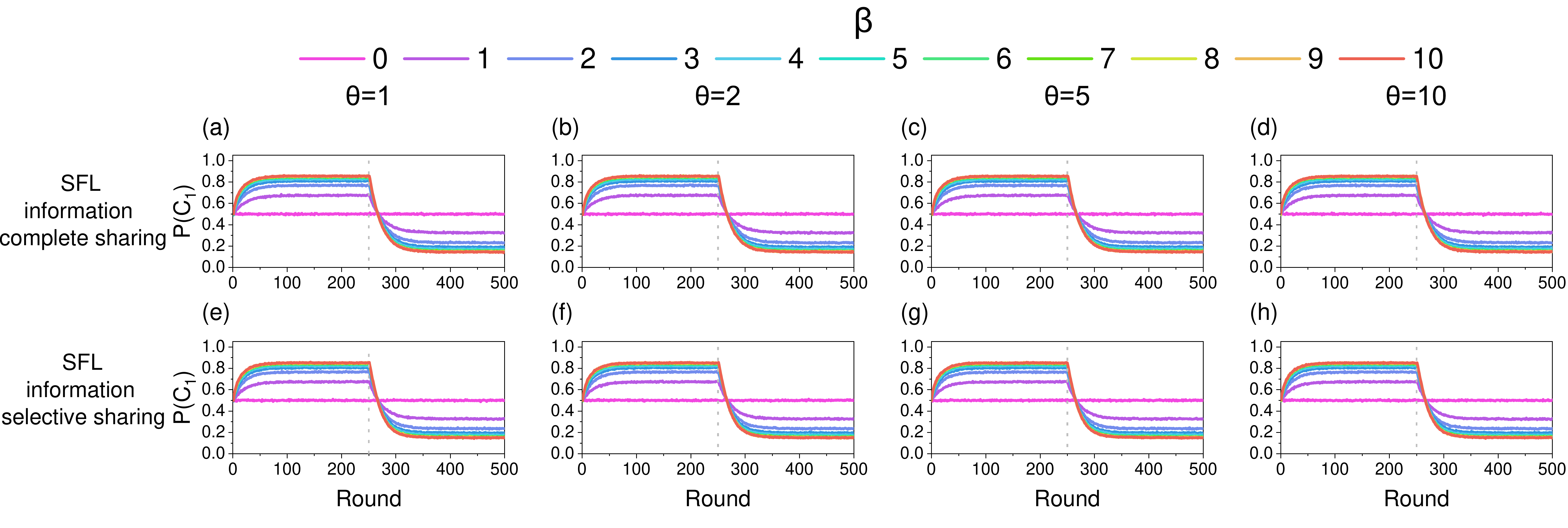}
		\caption{\textbf{Performance of SFL across inverse temperature $\beta$ (ranging from $0$ to $10$) under complete and selective sharing.} Each subplot shows the proportion of agents choosing $C_1$ over 500 rounds. The vertical dashed line marks the environmental reversal at $T/2$. Different colored curves represent different $\beta$ values. Rows correspond to a sharing regime: (a)--(d) complete sharing, (e)--(h) selective sharing. Columns, from left to right, correspond to $\theta=1$, $2$, $5$, and $10$. SFL shows the same qualitative trends as DB, but with a systematically smaller peak-to-trough amplitude due to the feature competition mechanism.}
		\label{figS12:beta_SFL}
	\end{figure*}

\begin{figure*}[htbp]
		\centering
		\includegraphics[width=0.8\textwidth]{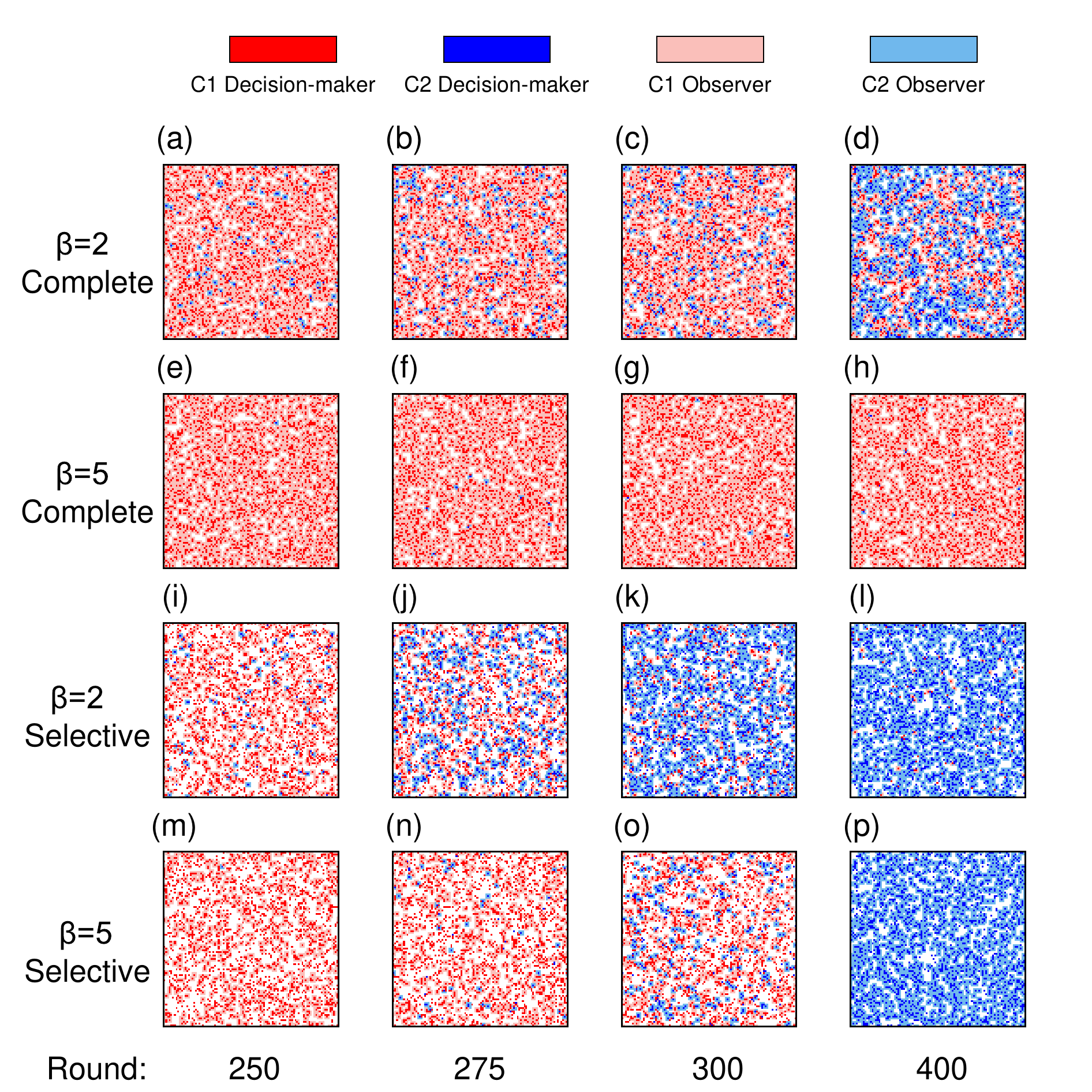}
		\caption{\textbf{Spatial snapshots of VS at $\beta=2$ and $\beta=5$ under complete and selective sharing.} Each panel shows the $100\times100$ lattice at rounds $250$, $275$, $300$, and $400$ (columns, with reversal at $T/2=250$); the four panels in each group correspond to these rounds in this order. Rows correspond to: (a)--(d) complete sharing, $\beta=2$; (e)--(h) complete sharing, $\beta=5$; (i)--(l) selective sharing, $\beta=2$; (m)--(p) selective sharing, $\beta=5$. Red and blue denote decision-makers who chose $C_1$ and $C_2$; light red and light blue denote observers whose demonstrator selected $C_1$ and $C_2$, respectively. In complete sharing, higher $\beta$ intensifies lock-in; in selective sharing, higher $\beta$ slows propagation but enables more complete reorientation.}
		\label{figS13:beta_VS_spatial}
	\end{figure*}

\begin{figure*}[htbp]
		\centering
		\includegraphics[width=0.8\textwidth]{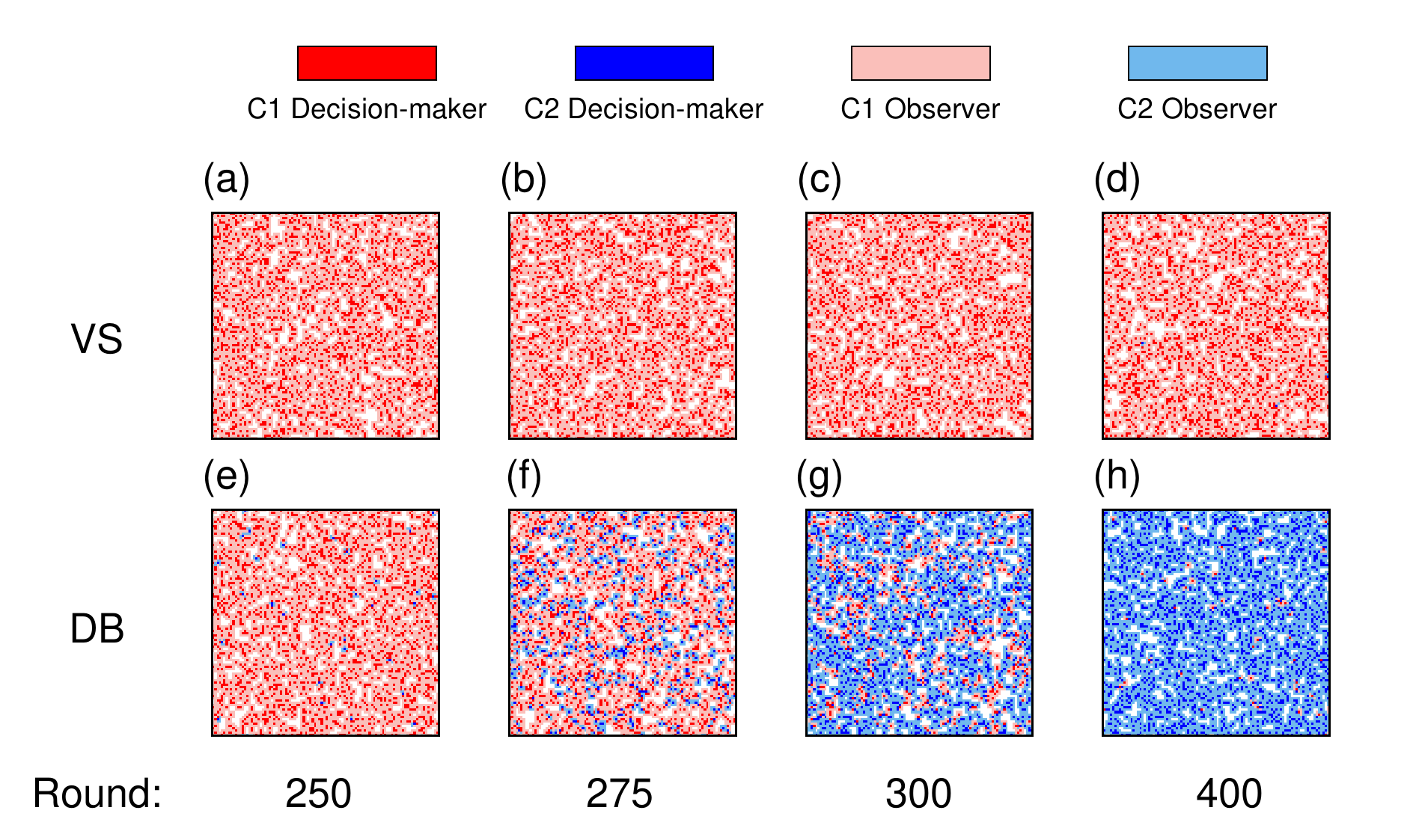}
		\caption{\textbf{Spatial snapshots of VS and DB at $\beta=10$ under complete sharing.} Each panel shows the $100\times100$ lattice at rounds $250$, $275$, $300$, and $400$ (columns, with reversal at $T/2=250$); the four panels in each group correspond to these rounds in this order. Rows correspond to: (a)--(d) VS; (e)--(h) DB. Red and blue denote decision-makers who chose $C_1$ and $C_2$; light red and light blue denote observers whose demonstrator selected $C_1$ and $C_2$, respectively. VS remains frozen in the old preference with virtually no reorientation; DB exhibits a coherent wave-like transition, achieving near-complete switching by round 400.}
		\label{figS14:beta_VS_DB_spatial}
	\end{figure*}

	This appendix presents supplementary results for the inverse temperature $\beta$. Fig.~\ref{figS11:beta_DB} and Fig.~\ref{figS12:beta_SFL} show the $\beta$-dependence of DB and SFL, which are summarized in the main text. Fig.~\ref{figS13:beta_VS_spatial} provides spatial snapshots of VS under both sharing regimes, and Fig.~\ref{figS14:beta_VS_DB_spatial} contrasts VS with DB under complete sharing, visualizing the mechanisms discussed in the main text.
	
	We first examine DB, which exhibits the cleanest $\beta$-dependence among the three strategies (Fig.~\ref{figS11:beta_DB}). In complete sharing, higher $\beta$ accelerates pre-reversal convergence and enables more definitive post-reversal switching. In selective sharing, DB shows the same monotonic benefit from increased $\beta$. Crucially, DB never exhibits VS-style lock-in under each sharing regime, regardless of $\beta$---the population always successfully tracks environmental changes, with higher $\beta$ yielding deeper convergence rather than stagnation. This robustness directly confirms the mechanistic advantage of the DB architecture: by restricting social influence to a temporary working copy $Q'_i$ that is reset each decision round, DB prevents social information from permanently affecting the core $Q_i$-values. Social observations thus modulate only transient decision biases, leaving the long-term valuation system intact and responsive to individual experience.
	
	SFL exhibits qualitatively similar trends across different $\beta$ values (Fig.~\ref{figS12:beta_SFL}): higher $\beta$ leads to more complete switching, yet the peak-to-trough gap (i.e., the difference between the pre-reversal peak and the post-reversal trough) remains systematically narrower than that of DB. Unlike the speed--depth trade-off analyzed for VS in the main text, in which a faster response is bought with a shallower recovery, this contraction reflects a uniformly weaker social amplification and persists across the whole range of $\beta$. In complete sharing, the peaks of SFL consistently fall below the near-perfect consensus of DB, and its post-reversal recovery remains shallower than that of DB. In selective sharing, the same narrowing of the peak-to-trough gap persists. This stems from the feature competition mechanism: as self-learning progresses, non-social feature weights gradually suppress the relative contribution of the social-frequency feature to $Q_i$, limiting the maximum consensus SFL can achieve regardless of $\beta$. Importantly, SFL successfully tracks environmental reversals without VS-style lock-in across both sharing regimes, confirming that its dynamic weight adjustment, while less potent than the transient working-copy bias of DB, still limits the long-term influence of social information on valuations.
	
	The spatial snapshots of VS (Fig.~\ref{figS13:beta_VS_spatial}) visualize the mechanisms described in the main text. In complete sharing, at $\beta=2$ (Figs.~\ref{figS13:beta_VS_spatial}a--~\ref{figS13:beta_VS_spatial}d), the population switches relatively quickly after reversal but leaves substantial residual old-option patches; at $\beta=5$ (Figs.~\ref{figS13:beta_VS_spatial}e--~\ref{figS13:beta_VS_spatial}h), lock-in intensifies markedly---old-option patches occupy nearly the entire lattice at round 400, and the population remains trapped in the outdated preference. This occurs because low exploration noise at high $\beta$ allows the pseudo-reward mechanism of VS to drive the population to a unanimous pre-reversal preference; once the environment reverses, the entrenched valuation bias cannot be overcome. In selective sharing, at $\beta=2$ (Figs.~\ref{figS13:beta_VS_spatial}i--~\ref{figS13:beta_VS_spatial}l), switching is faster but with some residual old preferences; at $\beta=5$ (Figs.~\ref{figS13:beta_VS_spatial}m--~\ref{figS13:beta_VS_spatial}p), the wave front of $C_2$ propagates more slowly across the lattice, yet by round 400, the population achieves near-complete preference reversal. The spatial patterns confirm that selective sharing filters out the noise of failed choices of the old option, enabling even low-exploration (high $\beta$) populations to gradually reorient as correct signals accumulate and propagate through local neighborhoods.
	
	The contrast between VS and DB at high $\beta$ is further illustrated in Fig.~\ref{figS14:beta_VS_DB_spatial}. At $\beta=10$ in complete sharing, VS (Figs.~\ref{figS14:beta_VS_DB_spatial}a--~\ref{figS14:beta_VS_DB_spatial}d) does not reorient after reversal: the lattice remains overwhelmingly dominated by $C_1$-choosing agents (red) through round 400. DB (Figs.~\ref{figS14:beta_VS_DB_spatial}e--~\ref{figS14:beta_VS_DB_spatial}h), by contrast, exhibits a gradual and coherent wave-like transition from $C_1$ to $C_2$: blue regions expand steadily across the lattice, achieving near-complete reorientation by round 400. This side-by-side comparison directly demonstrates that the separation of core and working values in DB preserves the population's capacity for adaptation even under conditions of near-zero exploration noise, whereas the permanent pseudo-reward accumulation of VS renders the collective incapable of escaping outdated valuations.
	
	\clearpage
	
	\section{Supplementary Results for Decision-Maker Proportion}
	\label{sec:appendix_rho}
	
\begin{figure*}[htbp]
		\centering
		\includegraphics[width=1\textwidth]{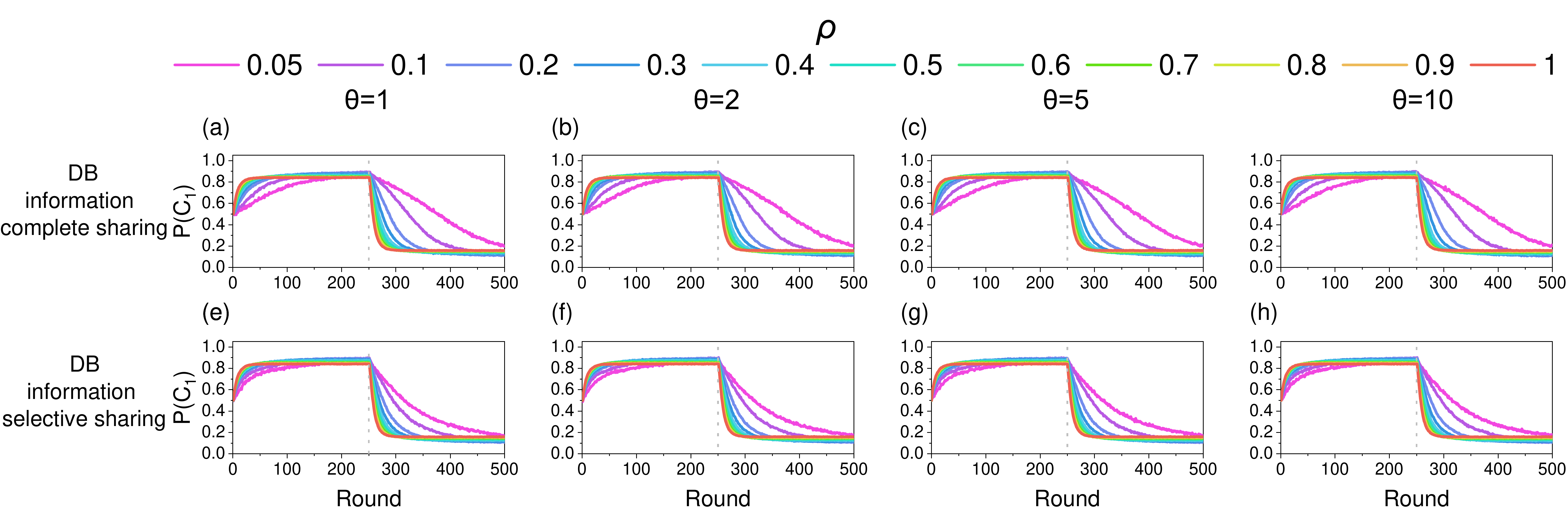}
		\caption{\textbf{Performance of DB across decision-maker proportion $\rho$ (ranging from $0.05$ to $1.0$) under complete and selective sharing.} Each subplot shows the proportion of agents choosing $C_1$ over 500 rounds. The vertical dashed line marks the environmental reversal at $T/2$. Different colored curves represent different $\rho$ values. Rows correspond to a sharing regime: (a)--(d) complete sharing, (e)--(h) selective sharing. Columns, from left to right, correspond to $\theta=1$, $2$, $5$, and $10$. DB successfully tracks the reversal at all $\rho$ values in both regimes, with higher $\rho$ accelerating switching but yielding shallower post-reversal recovery.}
		\label{figS15:DB_rho}
	\end{figure*}

\begin{figure*}[htbp]
		\centering
		\includegraphics[width=1\textwidth]{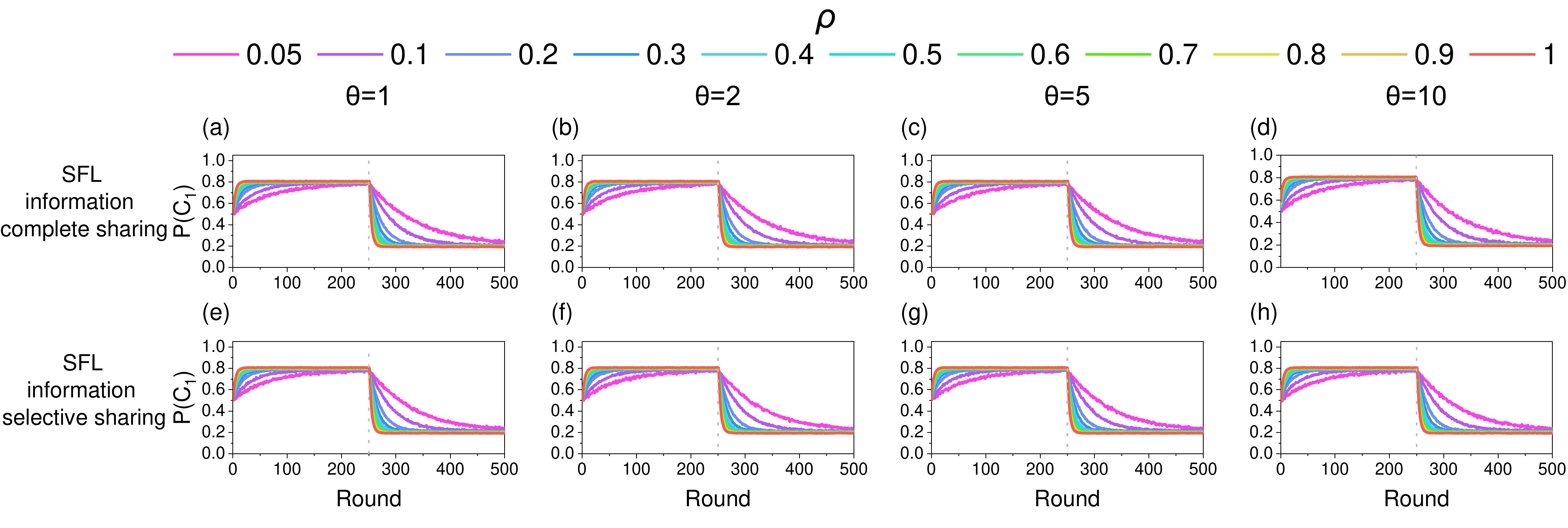}
		\caption{\textbf{Performance of SFL across decision-maker proportion $\rho$ (ranging from $0.05$ to $1.0$) under complete and selective sharing.} Each subplot shows the proportion of agents choosing $C_1$ over 500 rounds. The vertical dashed line marks the environmental reversal at $T/2$. Different colored curves represent different $\rho$ values. Rows correspond to a sharing regime: (a)--(d) complete sharing, (e)--(h) selective sharing. Columns, from left to right, correspond to $\theta=1$, $2$, $5$, and $10$. SFL shows the same qualitative trends as DB, but with peaks systematically lower and post-reversal recovery shallower due to the feature competition mechanism.}
		\label{figS16:SFL_rho}
	\end{figure*}

\begin{figure*}[htbp]
		\centering
		\includegraphics[width=0.8\textwidth]{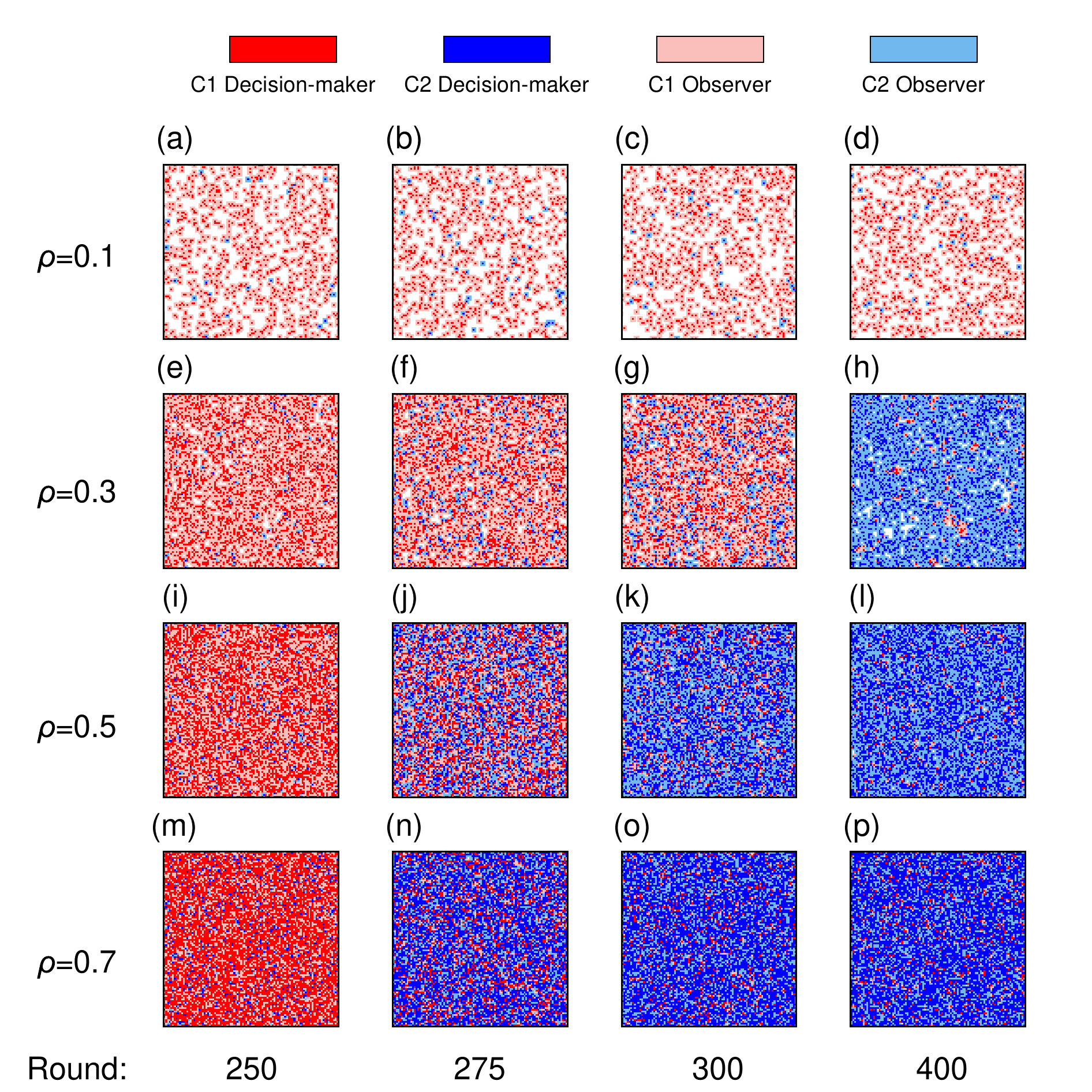}
		\caption{\textbf{Spatial snapshots of VS under complete sharing at different decision-maker proportions $\rho$.} Each panel shows the $100\times100$ lattice at rounds $250$, $275$, $300$, and $400$ (columns, with reversal at $T/2=250$); the four panels in each group correspond to these rounds in this order. Rows correspond to: (a)--(d) $\rho=0.1$; (e)--(h) $\rho=0.3$; (i)--(l) $\rho=0.5$; (m)--(p) $\rho=0.7$. Red and blue denote decision-makers who chose $C_1$ and $C_2$; light red and light blue denote observers whose demonstrator selected $C_1$ and $C_2$, respectively. A threshold effect is visible: at $\rho=0.1$, no coherent reorientation occurs; at $\rho=0.3$, reorientation is partial at round 300 and essentially complete by round 400, the most thorough of the four cases; at $\rho=0.5$, switching is rapid and nearly complete; at $\rho=0.7$, switching is faster still but leaves more residual $C_1$ patches, so the eventual convergence is less thorough.}
		\label{figS17:spatial_VS_rho}
	\end{figure*}

	This appendix presents supplementary results for the decision-maker proportion $\rho$. Fig.~\ref{figS15:DB_rho} and Fig.~\ref{figS16:SFL_rho} show the performance of DB and SFL across different $\rho$ values, while Fig.~\ref{figS17:spatial_VS_rho} provides spatial snapshots of VS under complete sharing, visualizing the threshold mechanism discussed in the main text.
	
	Fig.~\ref{figS15:DB_rho} presents the response of DB to varying $\rho$ in both sharing regimes. In complete sharing (Figs.~\ref{figS15:DB_rho}a--~\ref{figS15:DB_rho}d), DB successfully tracks environmental reversals at all $\rho$ values, including $\rho=0.05$ where VS failed entirely. This robustness stems from the architectural insulation of DB: social observations modulate only the temporary working copy $Q'_i$, leaving the core $Q_i$-values untouched. Even when decision-makers are sparse and social signals are weak or delayed, DB agents continue to update their core valuations through direct individual experience, gradually accumulating correct reward information and eventually reorienting after reversal. However, the quantitative trends mirror those of VS: lower $\rho$ yields higher pre-reversal peaks (due to stronger amplification by observers) but slower switching; higher $\rho$ accelerates switching but produces shallower post-reversal recovery due to reduced observer amplification. In selective sharing (Figs.~\ref{figS15:DB_rho}e--~\ref{figS15:DB_rho}h), DB similarly performs well across all $\rho$, with the clean social signals further enhancing switching speed and depth compared to complete sharing. Notably, the post-reversal recovery of DB is consistently more complete than that of VS in both regimes, reflecting that its core values are not directly updated by conflicting social signals.
	
	SFL exhibits the same qualitative trends as DB across all $\rho$ values (Fig.~\ref{figS16:SFL_rho}). In both sharing regimes, SFL successfully tracks environmental changes for every $\rho$ from $0.05$ to $1.0$, confirming that its dynamic feature-weight mechanism, like the working-copy insulation of DB, prevents the type of catastrophic lock-in observed for VS at low $\rho$ in complete sharing. However, the extreme values of SFL are systematically contracted relative to DB: its pre-reversal peaks are consistently lower, and its post-reversal recovery is consistently shallower. This contraction is the same signature of the feature competition mechanism discussed in previous sections: non-social feature weights gradually suppress the relative contribution of the social feature to $Q_i$ as self-learning accumulates, limiting both the highest consensus SFL can reach and the lowest residual old-option preference it can attain, regardless of $\rho$. The qualitative $\rho$-dependent trade-off---higher $\rho$ yielding faster switching but shallower recovery---remains preserved.
	
	Fig.~\ref{figS17:spatial_VS_rho} visualizes the spatial dynamics underlying the threshold behavior of VS under complete sharing. At $\rho=0.1$ (Figs.~\ref{figS17:spatial_VS_rho}a--~\ref{figS17:spatial_VS_rho}d), the lattice after reversal shows only isolated decision-maker clusters (red and blue spots), with vast regions of observers receiving no social information. The old $C_1$ preference persists throughout the lattice, and no coherent wave of $C_2$ emerges by round 400. At $\rho=0.3$ (Figs.~\ref{figS17:spatial_VS_rho}e--~\ref{figS17:spatial_VS_rho}h), the population achieves a relatively complete transition, with blue regions expanding coherently, although a small number of red patches remain and a small fraction of observers still have no decision-maker to observe. At $\rho=0.5$ (Figs.~\ref{figS17:spatial_VS_rho}i--~\ref{figS17:spatial_VS_rho}l), the density of decision-makers increases further, blue regions spread more widely, and red residuals diminish. At $\rho=0.7$ (Figs.~\ref{figS17:spatial_VS_rho}m--~\ref{figS17:spatial_VS_rho}p), the switching is rapid: blue fronts sweep across the lattice, and by round 400 the lattice is largely dominated by the new optimal option, although more $C_1$-choosing agents survive than at $\rho=0.5$. This larger residual reflects the trade-off described in the main text: at large $\rho$ switching is faster but the final convergence is less thorough.
	
	\clearpage
	
	\section{Supplementary Results for Cyclic Reversals}
	\label{sec:appendix_flip}
	
\begin{figure*}[htbp]
		\centering
		\includegraphics[width=1\textwidth]{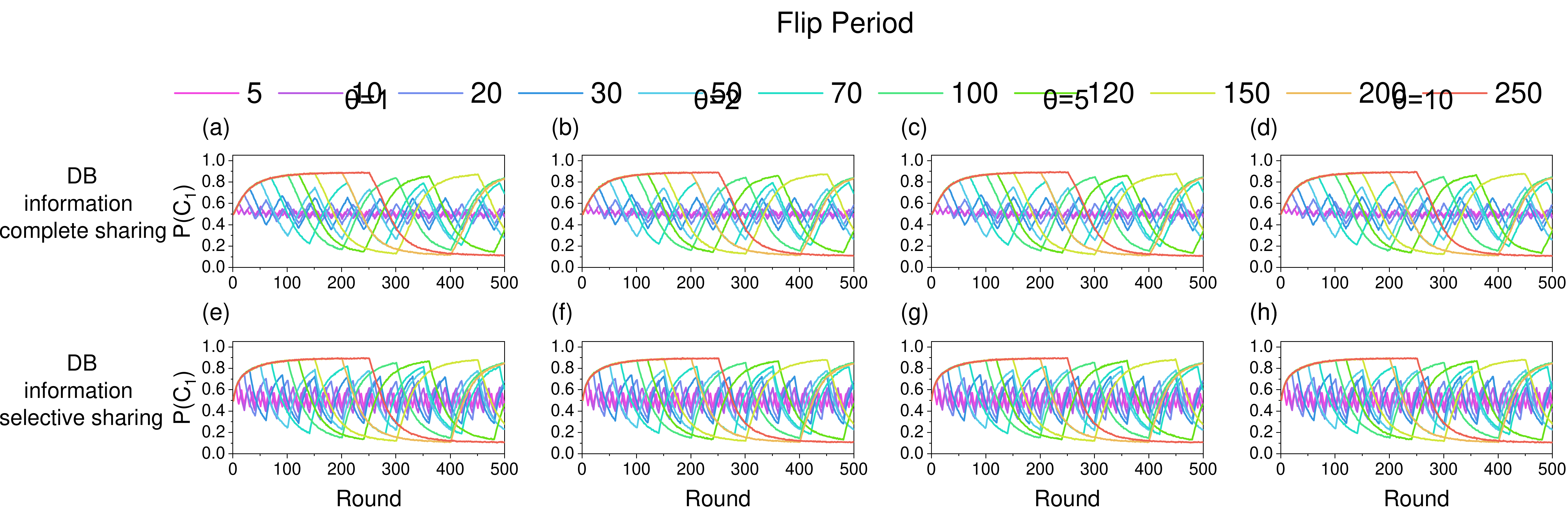}
		\caption{\textbf{Performance of DB across flip periods (ranging from 5 to 250 rounds) under complete and selective sharing.}
			Each subplot shows the proportion of agents choosing $C_1$ over 500 rounds, averaged over 10 independent realizations. Different colored curves represent different flip periods. Rows correspond to a sharing regime: (a)--(d) complete sharing, (e)--(h) selective sharing. Columns, from left to right, correspond to $\theta=1$, $2$, $5$, and $10$. The tracking amplitude increases with flip period and saturates at approximately 120 rounds; the mean proportion remains centered around $0.5$ across all periods.}
		\label{figS18:DB_flip}
	\end{figure*}

\begin{figure*}[htbp]
		\centering
		\includegraphics[width=1\textwidth]{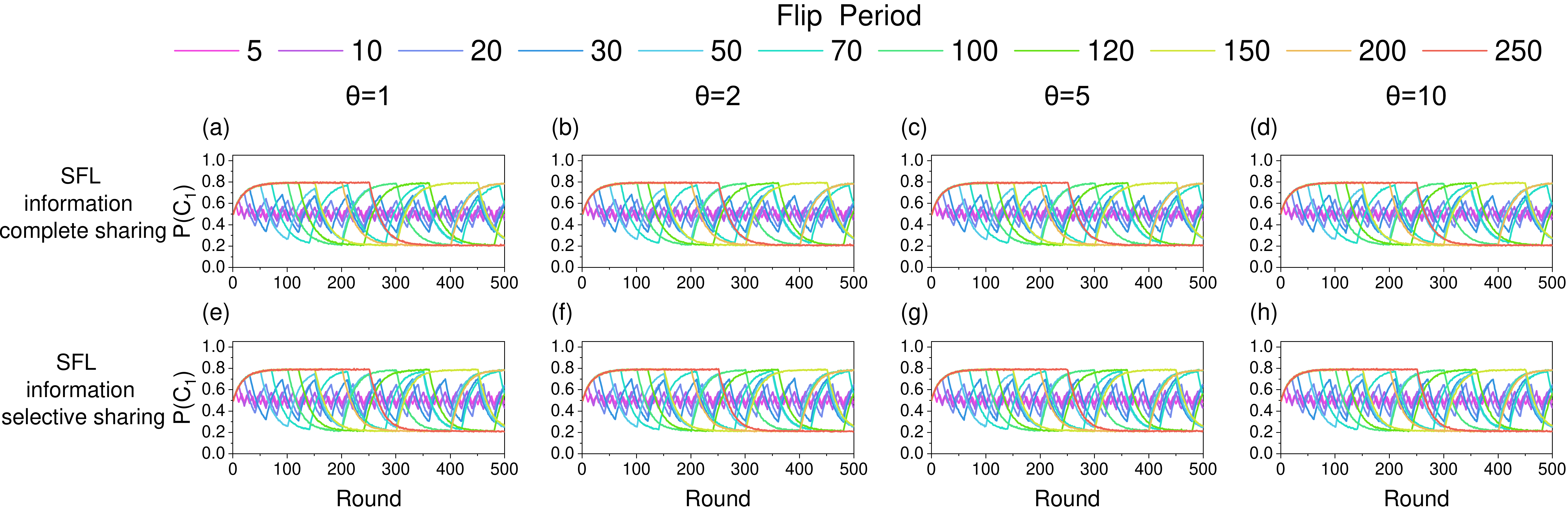}
		\caption{\textbf{Performance of SFL across flip periods (ranging from 5 to 250 rounds) under complete and selective sharing.}
			Each subplot shows the proportion of agents choosing $C_1$ over 500 rounds, averaged over 10 independent realizations. Different colored curves represent different flip periods. Rows correspond to a sharing regime: (a)--(d) complete sharing, (e)--(h) selective sharing. Columns, from left to right, correspond to $\theta=1$, $2$, $5$, and $10$. SFL shows the same saturation pattern as DB but with systematically lower peaks and shallower post-reversal recovery due to the feature competition mechanism.}
		\label{figS19:SFL_flip}
	\end{figure*}

	This appendix complements Fig.~\ref{fig6:VS_flip} by presenting the tracking performance of DB (Fig.~\ref{figS18:DB_flip}) and SFL (Fig.~\ref{figS19:SFL_flip}) under the same cyclic reversal protocol.
	
	DB and SFL exhibit qualitatively similar behavior under cyclic reversals, differing mainly in the amplitude of their tracking response.
	
	In both sharing regimes, the mean proportion of DB remains centered around $0.5$ across all flip periods (Fig.~\ref{figS18:DB_flip}). This occurs because social information modulates only the temporary working copy $Q'_i$ without directly updating core $Q_i$-values; social bias can still transiently affect action selection and thus the reward samples, so this is not equivalent to pure self-learning. Since each cycle is symmetric about the reversal, agents spend comparable time near each option, and the cycle-averaged proportion therefore stays near $0.5$ while the amplitude grows. As the flip period increases from 5 to 250 rounds, the amplitude of the population's tracking response (i.e., the excursions above and below $0.5$) gradually increases, reaching saturation at approximately 120 rounds. This is because the $Q$-value update rule in DB depends only on the self-learning rate; each cycle must provide enough decision rounds for $Q$-values to approach the true reward probabilities. When the period is shorter than 120 rounds, agents have not yet converged before the next flip; at 120 rounds, the period is sufficiently long for $Q$-value saturation to be achieved within each cycle---extending the period further yields no additional gain. The saturation point and the saturated amplitude remain largely unchanged across sharing regimes, although selective sharing can sharpen the transient social bias. This pattern reveals that DB in a periodic environment operates with social information serving only as a transient behavioral perturbation; its adaptability is thus governed by the match between the self-learning time scale and the environmental change frequency.
	
	SFL exhibits the same qualitative saturation pattern as DB, with peaks rising and post-reversal recovery becoming more complete as the period lengthens and saturating at approximately 120 rounds (Fig.~\ref{figS19:SFL_flip}). This arises because SFL, like DB, does not consolidate social information into permanent pseudo-reward accumulation in $Q$-values; the social feature weight is dynamically adjusted through prediction errors, and individual experience remains the core driver of $Q$-value updates. However, the extreme values of SFL are systematically contracted relative to DB---peaks are lower and post-reversal recovery is shallower across all periods and both sharing regimes. The root cause lies in the feature competition mechanism: as self-learning progresses, non-social feature weights continue to grow with real reward convergence, progressively suppressing the relative contribution of the social-frequency feature to $Q_i$. Consequently, even when the period is long enough for full individual convergence, the amplification effect of social information on group consensus is less stable and persistent than the transient working-copy bias of DB. Meanwhile, the social weight must readapt to the new environmental direction after each reversal, and its recovery speed is constrained by the cumulative process of prediction errors, preventing SFL from immediately translating clean $Q$-value differences into strong behavioral biases as DB does. Thus, SFL retains the saturation behavior and period adaptability of DB, but with lower pre-reversal peaks and less complete post-reversal recovery.
	
	\clearpage
	
	\bibliography{apssamp}
	
\end{document}